\documentclass[journal=jacsat,manuscript=article]{achemso}
\usepackage{graphicx}
\usepackage{amsmath}
\usepackage{bm}
\usepackage{siunitx}
\usepackage{mleftright}
\usepackage{soul}
\usepackage{xcolor}
\usepackage[normalem]{ulem}

\newcommand{\rid}{vjK}
\newcommand{\pid}{v'j'K'}
\newcommand{\ridks}{vj}
\newcommand{\pidks}{v'j'}

\title{Rotational Effects and Alignment Control of a Spectator Bond in the D$_2$+OH$\rightarrow$D+DOH Reaction}

\author{Chengdong Yang}
\affiliation{Department of Chemistry, College of Science, Southern University of Science and Technology, Shenzhen, 518055, China}
\author{Pablo G. Jambrina}
\affiliation{Departamento de Química Física, Facultad de Ciencias Químicas, Universidad de Salamanca, Salamanca, 37008, Spain}
\author{Xueming Yang}
\affiliation{Department of Chemistry, College of Science, Southern University of Science and Technology, Shenzhen, 518055, China}
\author{Dong H. Zhang}
\affiliation{State Key Laboratory of Chemical Reaction Dynamics, Dalian Institute of Chemical Physics, Chinese Academy of Sciences, Dalian, 116023, China}
\email{zhangdh@dicp.ac.cn}
\author{F. Javier Aoiz}
\affiliation{Departamento de Química Física, Facultad de Ciencias Químicas, Universidad Complutense de Madrid, Madrid, 28040, Spain}
\email{aoiz@quim.ucm.es}
\author{Bin Zhao}
\email{zhaobin@sustech.edu.cn}
\affiliation{Department of Chemistry, College of Science, Southern University of Science and Technology, Shenzhen, 518055, China}

\begin{document}

\begin{tocentry}
  \centering
  \includegraphics{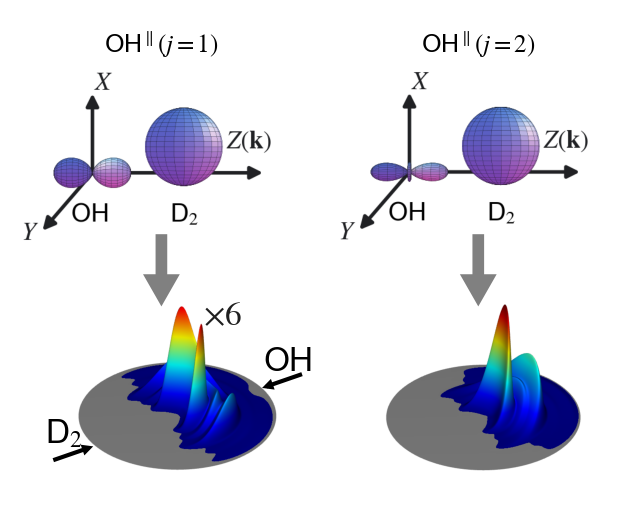}
\end{tocentry}

\newpage
\begin{abstract}
Stereodynamic control of chemical reactions has generally focused on aligning the reactive bond directly involved in bond breaking or formation. Here, using full-dimensional state-to-state adiabatic quantum dynamics calculations, we investigate the different effects of rotational excitation and spatial alignment of the nonreactive OH spectator bond in the D$_2(v_1=0,j_1=0)$+OH$(v_2=0,j_2=0,1,2)\rightarrow$ D+DOH reaction. Unpolarized OH rotational excitation has only weak and non-monotonic effects on reactivity and largely preserves the backward-peaked differential cross sections (DCSs), product kinetic-energy-release spectra, and product rotational distributions. In contrast, OH alignment provides strong stereodynamic control. For OH$(0,1)$, perpendicular alignment enhances reactivity, whereas parallel alignment strongly suppresses it, yielding a perpendicular/parallel integral-cross-section ratio approaching six. Parallel alignment also shifts the DCS maximum from approximately $176^\circ$ to $132^\circ$ as the collision energy increases from 0.25 to 0.32 eV. Quantum generalized deflection functions attribute this shift to the increasing contribution of $J>10$ partial waves. More detailed polarization-dependent DCS (PDDCS) analysis shows that destructive quadrupole interference cancels 91\% of the monopole contribution at $180^\circ$ for parallel OH$(0,1)$ at 0.32 eV, whereas an additional hexadecapole contribution partly compensates for this suppression for OH$(0,2)$. The intrinsic PDDCSs reveal preferential reactivity of high-$|K|$ (side-on) helicity channels, consistent with the transition-state geometry. An unexpected sideways-directed $I_{00}$ helicity component further exposes angular behavior hidden in the predominantly backward-scattered unpolarized DCS. These findings extend stereodynamic control beyond the reactive bond and establish spectator-moiety alignment as a broadly relevant route to controlling polyatomic reactivity and product scattering directions without additional internal energy.
\end{abstract}

\maketitle

\section{Introduction}

Controlling chemical reactivity requires manipulation of the way in which
energy and angular momentum are partitioned among the reactants. Initial state
selection offers a direct means of changing the incident scattering wave packet
and, consequently, its access to the transition-state
region.\cite{Levine2005,GuoLiu2016,Li2020} Different molecular motions can
therefore exert distinct dynamical leverage. Reactant excitation aligned strongly
with a bond-breaking or bond-forming coordinate can facilitate the
corresponding motion,\cite{liu_vibrational_2016} whereas excitation of a weakly coupled coordinate is
commonly expected to act as a spectator.\cite{JiangGuo2013,GuoJiang2014} Quantum 
dynamical studies have nevertheless shown that this active-mode/spectator-mode 
division is useful rather than absolute. The geometry 
of the transition state can impede or enable energy flow from a nominally spectator coordinate, allowing the same mode to be ineffective in one reaction yet to enhance or suppress reactivity in another.
\cite{Zhao2015JACS,Li2015JPCA,Stei2018Spectator,Michaelsen2020Spectator,Liu2020Spectator}

State-to-state reactive scattering provides the most detailed characterization of
elementary chemical reactions, in which the quantum states of both the reactants
and products are experimentally or theoretically specified. For polyatomic reactions, the nonreactive moiety can play an important role in determining the reaction dynamics even when it is not directly involved in bond breaking or formation.\cite{Liu2020Spectator,tan_revealing_2025} However, in the prototypical $\mathrm{H_2+OH\rightarrow H+H_2O}$ reaction and its isotopologues, the O--H bond largely retains its vibrational identity during hydrogen abstraction and therefore behaves as a spectator mode. Previous full-dimensional quantum dynamical studies have established that vibrational excitation of OH has only a limited effect on the overall reactivity, while predictably modifying the product vibrational distribution.\cite{Strazisar2000,Liu2012FD,Chen2013PES,Zhao2014SMatrix,Zhao2016} In contrast, much less is known about the dynamical consequences of OH rotational excitation.

Unlike vibrational excitation, rotational excitation changes the angular
momentum and helicity content of the entrance channel without appreciably
modifying the vibrational coordinate or equilibrium bond length. It
alters partial-wave interference, steric accessibility, and the
angular distribution of the products. Such effects have been demonstrated in atom--diatom reactions and, more recently, in reactions involving OH-containing
reactants.\cite{Jambrina2016Rotation,Jiao2022Rotation,Xu2024OHClRotation}
Spatially preparing the magnetic sublevels within a fixed $(v,j)$ manifold
provides an additional and largely independent means of controlling the
reaction. Specific alignments preferentially select different reactant approach geometries at exactly the same internal energy, thereby
separating the role of reagent polarization from that of vibrational
excitation. Alignment control has been used to manipulate reactive cross
sections, scattering resonances, and product angular distributions in systems
such as H~+~HD, aligned inelastic collisions, and related stereodynamical
reactions.\cite{deMiranda1998,deMiranda2004,Aldegunde2005Polar,Aldegunde2008Limits,wang_steric_2011,wang_differential_2016,pan_direct_2017,Zhao2021OHQuench,Wang2023HHD,Jambrina2023D2,Balakrishnan2024,Xu2025ClH2,Xu2025HBr}

A key limitation of these stereodynamical studies is that alignment control has generally been applied to the reactive bond---that is, to the bond that is
broken or formed during the reaction. This is natural for triatomic reactions,
where the aligned diatomic bond is directly involved in the reaction coordinate.
Tetra-atomic systems offer a qualitatively different possibility: the
alignment of a nonreactive bond can be controlled even though that bond is
neither broken nor newly formed. The resulting stereodynamic response therefore
probes how the spatial arrangement of a spectator moiety influences reactive
access to the transition state, angular-momentum disposal, and product recoil.
Despite its conceptual importance, this form of spectator-bond stereodynamics
has remained largely unexplored in full-dimensional four-atom abstraction
reactions.

The $\mathrm{D_2+OH\rightarrow D+DOH}$ reaction is an ideal system for
addressing this problem. The O--H bond is spectator-like with respect to D--D
bond cleavage, but its rotation introduces angular momentum into the collision,
while alignment of the OH axis constrains the approach of D$_2$ toward
the reactive O atom. This alignment does not distinguish the O and H ends, so
the geometric interpretation is head--tail averaged. Previous experimental and theoretical studies have
established mode-specific energy disposal and a predominantly direct-rebound
mechanism, characterized by backward-scattered D atoms and substantial
excitation of the newly formed OD stretch in
DOH.\cite{Strazisar2000,Liu2012FD,Chen2013PES,Zhao2014SMatrix,Zhao2016} These
studies, however, did not distinguish the effects arising from O--H rotational
excitation from those associated with the spatial alignment of the nonreactive
O--H axis.

Here, we investigate the rotational and alignment control of the title reaction by comparing unpolarized OH$(v_2=0,j_2=0,1,2)$ ensembles with those resulting from the parallel and perpendicular O–H internuclear axis preparations with respect to the initial relative velocity for $j_2=1$ and 2 at collision energies of 0.25,
0.28, and 0.32 eV. This comparison isolates stereodynamic control of the
nonreactive O--H bond from the more familiar case in which the reactive bond
itself is aligned. Integral and differential cross sections (ICSs and DCSs), product-state
distributions, and angle--energy maps are used to determine whether rotational
excitation modifies the underlying reaction pathway or primarily affects access
to the transition-state region. To clarify the corresponding angular-momentum
and coherence mechanisms, the results are further analyzed using
polarization-dependent differential cross sections (PDDCSs) and quantum
generalized deflection functions (QM
GDFs).\cite{deMiranda2004,GonzalezSanchez2011,jambrina_angular_2018}

\section{Theory}

\begin{figure}[t]
\includegraphics{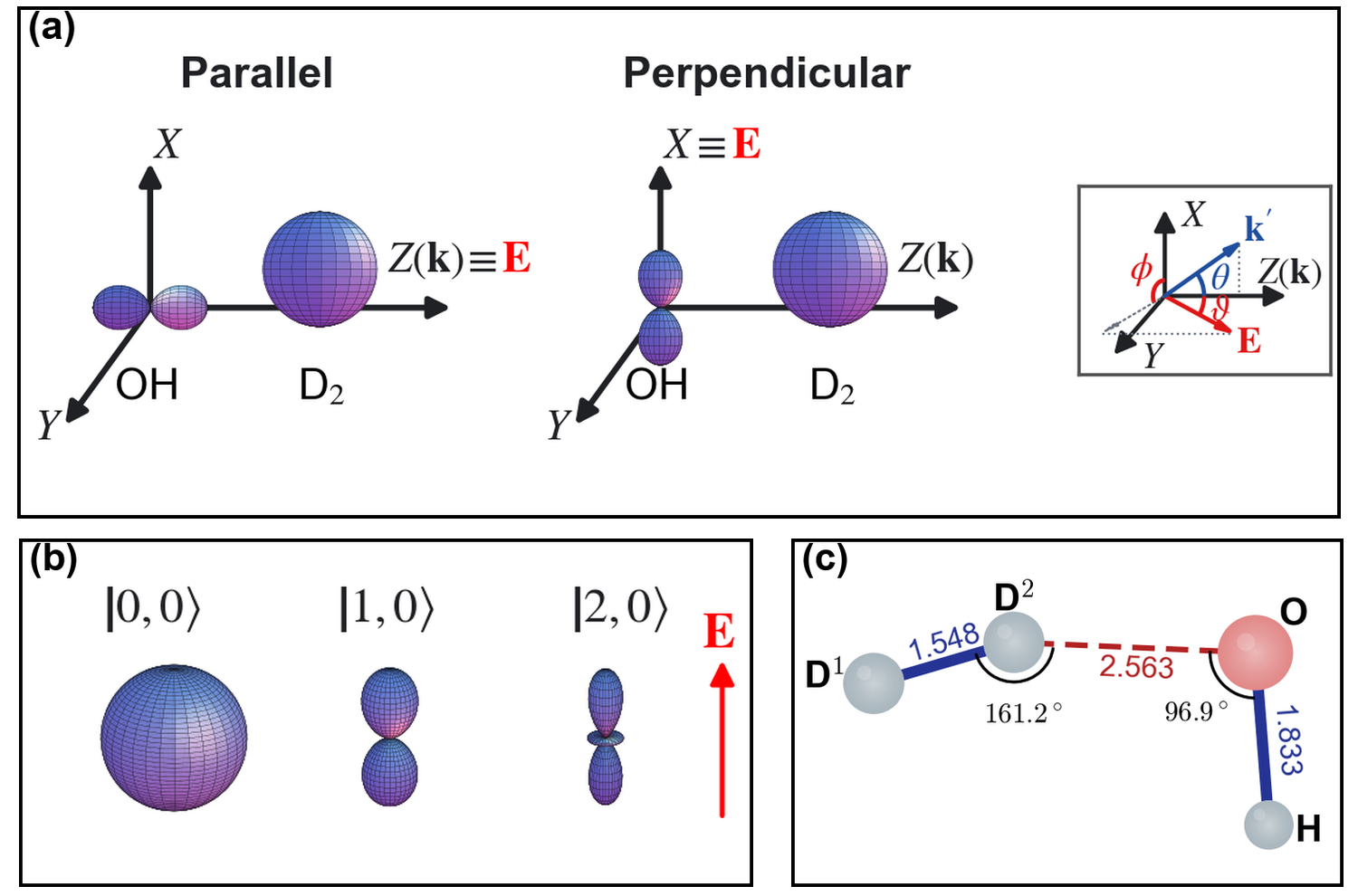}
\caption{(a) Schematic of two collision configurations obtained by rotation for OH$(0,1)$ in the asymptotic region. (b) Spatial distribution for space-fixed $Z$ components $m=0$ of OH rotational states $j_2=0,1,2$. The quantum state is denoted as $|j,m\rangle$. (c) Transition-state geometry of the D$_2$OH system on the CXXZ PES.}
\label{fig:comb-stereo-ts}
\end{figure}

The coordinate systems, Hamiltonian, and basis functions for the D$_2$+OH reaction have been well established, for example, in references~\cite{Xiao2011,liu_dynamics_2012,Zhao2016}.
The reactant--product decoupling (RPD) scheme\cite{Peng1998FD,Cvitas2011,Zhao2014SMatrix,ZhaoGuo2017} of the time-dependent wave packet method can be used to calculate state-to-state $S$ matrices. The quantum numbers $(v j K)$ and $(v' j' K')$ are used to denote those of the reactant and product channels, where $v\equiv(v_{1}v_{2})$,  $j\equiv(j_{1}j_{2}j_{12})$. $v_{1},j_{1}$ and $v_{2},j_{2}$ denote the ro-vibrational quantum numbers of D$_2$ and OH, respectively. 
$j_{12}$ is the initial rotational quantum number formed by coupling ${j}_1$ and ${j}_2$. $K$ is the projection of ${j}_{12}$ on the body-fixed (BF) $z$-axis and $K=K_1+K_2$, where $K_1$ and $K_2$ are the projection of $j_1$ and $j_2$ on the reactant BF $z$-axis, respectively. $v'\equiv(v_\mathrm{OD},v_b,v_\mathrm{OH})$ and $j'\equiv(j_\mathrm{DOH},K_a,K_c)$ represent the collective vibrational and asymmetric-top rotational quantum numbers of the product DOH, where $j_\mathrm{DOH}$ is the total rotational angular momentum quantum number of DOH, $K_a$ and $K_c$ denote the projections of ${j}_\mathrm{DOH}$ onto the principal $a$ and $c$ axes in the prolate and oblate symmetric-top limits, respectively.
$K'$ is the projection of ${j}_\mathrm{DOH}$ on the product BF $z'$-axis. The partial wave $J$-dependent scattering amplitudes are constructed from the helicity-resolved $S$ matrix by the partial-wave expansion
\begin{equation}
f_{\pid\leftarrow \rid}^J(\theta)
=\frac{1}{2ik_{in}}
(2J+1)\, d^J_{K'K}(\theta)
S^J_{\pid\leftarrow\rid},
\label{eq:sfmatrix}
\end{equation}
where $k_{in}$ is the entrance-channel wave number, and $\theta$ is the scattering angle between the incoming $\mathbf k$ and outgoing $\mathbf k'$ vectors, as shown in Figure~\ref{fig:comb-stereo-ts} (a). $d_{K'K}^J(\theta)$ is the reduced Wigner matrix. The scattering amplitude is obtained by summing over $J$
\begin{equation}
  f_{\pid\leftarrow \rid}(\theta)=\sum_Jf_{\pid\leftarrow \rid}^J(\theta).
\end{equation}

Alignment of molecules is an example of polarization and can be described by the multipolar expansion, where intrinsic PDDCSs and polarization moments are used to quantify alignment effects in the scattering process.\cite{deMiranda_Aoiz1999,de_miranda_interpretation_2004,Aldegunde2005Polar,brouard_rotational_2013,aoiz_new_2015}
Angular-momentum coupling and depolarization are important considerations in the stereodynamics of open-shell collision systems and have been investigated in OH\cite{paterson_orientation_2008} as well as in other open-shell molecules, including NO.\cite{nichols_steric_2015,sharples_non-intuitive_2018,heid_side-impact_2019}
For the sake of simplicity, we make the assumption that OH is a closed-shell molecule, which implies that the rotational angular momentum is uncoupled from the nuclear/electronic spin and the electronic orbital angular momenta.\cite{OrrEwingZare1994} 
Although the angular momenta couple to each other to give a resultant total angular momentum $\mathbf F$, the resulting depolarization is neglected.\cite{paterson_orientation_2008}
This approximation is based on the fact that nuclear spin-rotation depolarization can be avoided by employing a static Stark field, as presented in previous stereodynamical studies on the Li\cite{loesch_huge_1991,loesch_steric_1993}/Sr\cite{loesch_steric_1994,loesch_effect_1994}+HF reactions.
Since the D$_2$ molecule is treated as unpolarized, the state-to-state DCS for the collision of such a polarized system can be expressed as\cite{jambrina_stereodynamic_2021,Jambrina2023D2}
\begin{equation}
    \frac{d\sigma_{\pidks\leftarrow\ridks}}{d\Omega}(\theta|\vartheta,\phi)
    =\sum_{k=0}^{2j_2}\sum_{q=-k}^{k}(2k+1)\left[U_q^{(k)}(\theta)\right]^*A_0^{(k)}C_{kq}(\vartheta,\phi),
    \label{eq:dcs_pol}
\end{equation}
where $[U_q^{(k)}(\theta)]^*$ are the intrinsic unnormalized PDDCS that quantify the dependence of the state-to-state DCS on the polarization of the reactants $(\ridks)$, which yields products $(\pidks)$; 
$A_0^{(k)}=\langle j_20k0|j_20\rangle$ are the polarization parameters that define the preparation in the space-fixed (SF) frame when the initial rotational state for OH is the pure $|j\, m=0\rangle$ state, as shown in Figure~\ref{fig:comb-stereo-ts} (b); 
$C_{kq}(\vartheta,\phi)$ is the modified spherical harmonic and $(\vartheta,\phi)$ specify the direction of laser polarization in the scattering frame, which is defined by the $\mathbf k$ and $\mathbf k'$ vectors. Parallel configuration ($\parallel$) corresponds to $\vartheta=0$, while perpendicular configuration ($\perp$) corresponds to $\vartheta=\pi/2$. $\phi$ is set to zero by choosing the laser polarization in the scattering plane.
$k$ and $q$ denote the rank and component, respectively, of the tensor polarization moments that characterize the relative directions of reactant motion. $k$ identifies the particular type of multipole moment: $k=0$ for monopole, $k=1$ for dipole, and $k=2$ for quadrupole, etc. Only even ranks up to $2j_2$ contribute to an aligned reagent: $k=0,2$ for OH$(0,1)$ and $k=0,2,4$ for OH$(0,2)$. $q$ identifies the spatial directions associated with each multipole: $q=0$ components depend only on the populations of the helicity channels, while $q\neq0$ components stand for quantum coherence between different helicity channels. 

The intrinsic unnormalized PDDCS $U_q^{(k)}(\theta)$ in Eq.~(\ref{eq:dcs_pol}) can be calculated by
%
\begin{equation}
	U_q^{(k)}(\theta)=
	\frac 1 g \sum_{K'}\sum_{K_1}\sum_{K_2} 
	f_{\pid\leftarrow vj(K_1+K_2)}(\theta)
	f_{\pid \leftarrow  vj(K_1+K_2+q)}^{*}(\theta) \,\,
	\langle j_2K_2 \, kq|j_2 (K_2+q)\rangle,
	\label{eq:sqk}
\end{equation}
where $g=(2j_1+1)(2j_2+1)$. Since the present work studies the rotational and alignment effects of the OH reactant in the D$_2(v_1=0,j_1=0)$+OH$(v_2=0,j_2=0,1,2)\rightarrow$ D+DOH reaction,  the rotational quantum $j_1$ of D$_2$ is 0, so that $K_1=0$ and $K_2=K$. Eq.~(\ref{eq:sqk}) reduces to
\begin{equation}
	U_q^{(k)}(\theta)=
	\frac{1}{2j_2+1}\sum_{K'}\sum_{K} 
	f_{\pid\leftarrow vjK}(\theta)
	f_{\pid \leftarrow  vj(K+q)}^{*}(\theta) \,\,
	\langle j_2K \, kq|j_2 (K+q)\rangle.  
  \label{eq:sqk2}
\end{equation}
Particularly, for $q=0$, 
\begin{equation}
U_0^{(k)}(\theta)
=
\frac {1} {2j_2+1}\sum_{K} I_{KK}(\theta)\,\langle j_2 K,k0|j_2 K\rangle,
\label{eq:s20}
\end{equation}
where
\begin{equation}
I_{K K}(\theta)=\sum_{K'}
\left|f_{\pid\leftarrow\rid}(\theta)\right|^2
\label{eq:ikk}
\end{equation}
is the diagonal $K$ component of DCS in the helicity-resolved analysis. In particular, $U_0^{(0)}(\theta)$ is the unpolarized DCS.

The intrinsic renormalized PDDCSs are defined as \cite{deMiranda_Aoiz1999,Aldegunde2005Polar}
\begin{equation}
	\rho_{q}^{(k)}(\theta)=\frac{U_q^{(k)}(\theta)}{U_0^{(0)}(\theta)}.
    \label{eq:renpddcs}
\end{equation}
Their values give the relative contributions of the multipoles with the rank $k$ and the component $q$ to the reactivity of unpolarized reactants at a given scattering angle $\theta$.\cite{deMiranda_Aoiz1999}
%
%
%
The interest in the renormalized PDDCSs stems from the fact that they have well-defined ranges of allowed values. The closer the renormalized PDDCSs are to the limits of the allowed ranges, the more sensitive the reaction is to polarization effects.

We define the polarization component of the state-to-state DCS, $D_{kq}(\theta|\vartheta,\phi)$, to distinguish between the different contributions from each polarization component to the DCS as
\begin{equation}
   D_{kq}(\theta|\vartheta,\phi)=(2k+1)[U_q^{(k)}(\theta)]^*A_0^{(k)}C_{kq}(\vartheta,\phi),
    \label{eq:DCSpol}
\end{equation}
so that Eq.~(\ref{eq:dcs_pol}) can be rewritten as
\begin{equation}
    \frac{d\sigma_{\pidks\leftarrow\ridks}}{d\Omega}(\theta|\vartheta,\phi)=\sum_{kq}D_{kq}(\theta|\vartheta,\phi).
    \label{eq:DCSpolexp}
\end{equation}
This decomposition retains the signs of the coherent contributions, so an individual $D_{kq}$ term may be negative even though the total DCS is non-negative. Note that the polarization component $D_{00}(\theta)=U_0^{(0)}(\theta)$ is the unpolarized differential cross section, that is, when $A_0^{(k)}=\delta_{k,0}$.  

To discern interference between different total angular momenta, state-to-state polarization-dependent GDFs\cite{Jambrina2019PCCP} are defined as
\begin{align}
    Q_q^{(k)}(\theta,J)
    =&\frac{\sin{\theta}}{g}
    \sum_{K'}\sum_{J_1}\sum_{J_2}\sum_{K}
    \frac{\delta_{J_1,J}+\delta_{J_2,J}}{2}\nonumber\\
    \times&
    f_{\pid\leftarrow\rid}^{J_1}(\theta)
    \left[f_{\pid\leftarrow v j (K+q)}^{J_2}(\theta)\right]^*
    \langle j_2K\, kq|j_2 (K+q)\rangle.
\end{align}
QM GDFs that depend on the steric preparation of the reactants can be defined as
\begin{equation}
    Q^J_{\pidks\leftarrow\ridks}(\theta|\vartheta,\phi)=
    \sum_{k=0}^{2j_2}\sum_{q=-k}^k(2k+1)\left[Q_q^{(k)}(\theta,J)\right]^*
    A_0^{(k)}C_{kq}(\vartheta,\phi).
    \label{eq:gdf}
\end{equation}
The sum of QM GDFs over $J$ yields $\sin\theta \frac{d\sigma_{\pidks\leftarrow\ridks}}{d\Omega}$.
To compare contributions from different subsets of partial waves, the QM GDF is calculated by restricting the sum over a given $[J_i,J_k]$ range of $J$
\begin{equation}
   Q^{[J_i,J_k]}_{\pidks\leftarrow\ridks}(\theta|\vartheta,\phi)=\sum_{J=J_i}^{J_k}Q^J_{\pidks\leftarrow\ridks}(\theta|\vartheta,\phi).
\end{equation}
Notably, $Q^{[J_i,J_k]}_{\pidks\leftarrow\ridks}(\theta|\vartheta,\phi)$ includes coherence between partial waves outside the $[J_i,J_k]$ range; thus, it may be negative if destructive interference dominates.

\section{Results and Discussion}
The state-to-state calculations were performed on the accurate CXXZ potential
energy surface (PES),\cite{Chen2013PES} which was constructed using the neural
network method from approximately 17,000 \textit{ab initio} energies calculated
at the UCCSD(T)-F12a/AVTZ level of theory. Details of the calculation are presented 
in reference \cite{Zhao2016}. The scattering angle is defined as the direction of the outgoing DOH with respect to the incident OH direction, such that
$180^\circ$ corresponds to backward scattering of the DOH product.\cite{Zhao2016}

\subsection{Spectator behavior of OH rotational excitation}

Table~\ref{tab:ics} lists the total reactive ICSs in the unpolarized configuration for the three OH rotational states.
The influence of OH rotation on the reactivity is weak and non-monotonic. Relative to OH$(0,0)$, the unpolarized ICSs for OH$(0,1)$ and OH$(0,2)$ increase by approximately 6\% and 18\%, respectively, at 0.25 eV;
they differ by only 1\% and 2\% at 0.28 eV; and they decrease by about 3\% and 8\% at 0.32 eV.

\begin{table}[t]
\caption{Total reactive ICSs (in $a_0^2$) for the title
reaction.}
\label{tab:ics}
\begin{tabular}{cc@{\quad}ccc}
OH$(0,j_2)$ & $E_c$ (eV) & unpolarized & Parallel & Perpendicular \\
\hline
          & 0.25 & 0.1068 & – & – \\
OH$(0,0)$ & 0.28 & 0.3035 & – & – \\
          & 0.32 & 0.7579 & – & – \\
\hline
          & 0.25 & 0.1135 & 0.0319 & 0.1516 \\
OH$(0,1)$ & 0.28 & 0.3066 & 0.0798 & 0.4133 \\
          & 0.32 & 0.7332 & 0.1687 & 1.0053 \\
\hline
          & 0.25 & 0.1261 & 0.1166 & 0.1568 \\
OH$(0,2)$ & 0.28 & 0.3106 & 0.2555 & 0.3984 \\
          & 0.32 & 0.6936 & 0.5282 & 0.9073 \\
\end{tabular}
\end{table}

\begin{figure}[t]
\includegraphics{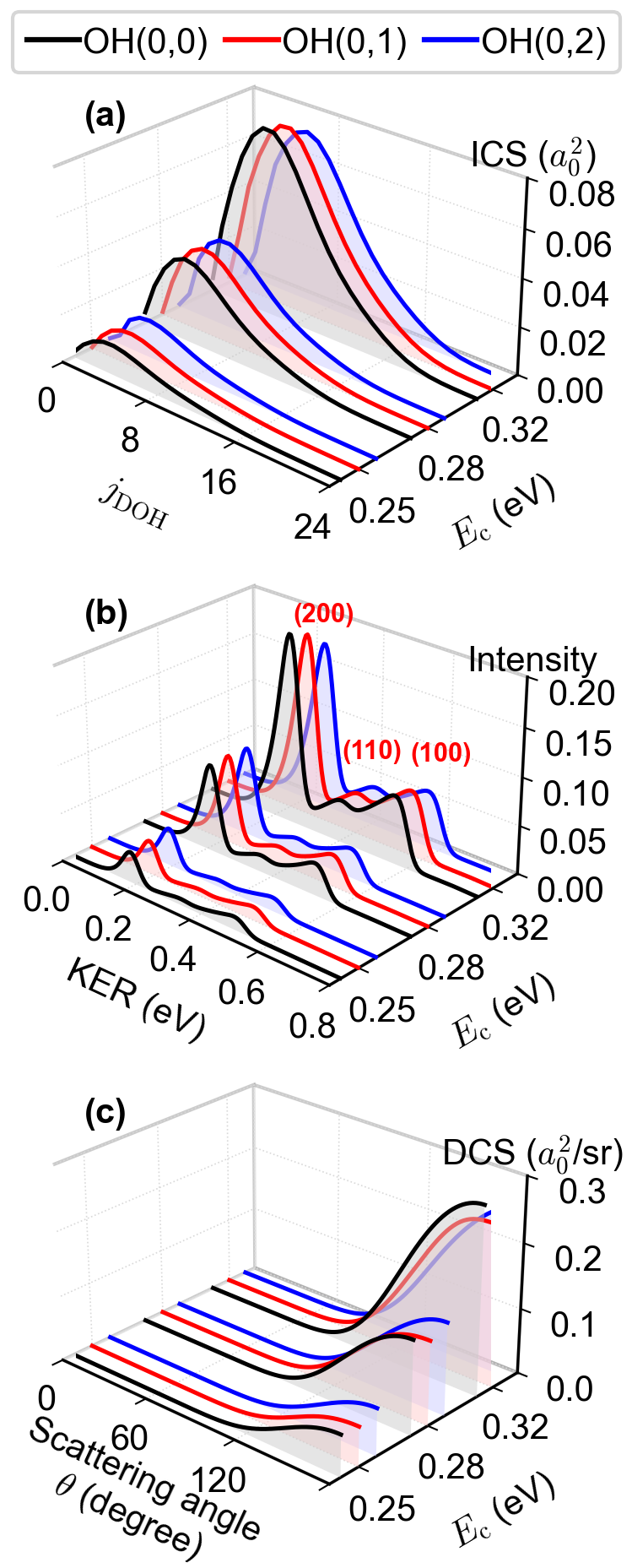}
\caption[Physical properties for OH rotational excitation]{DOH product rotational distributions, the product kinetic energy release spectra, and the product angular distributions of the title reaction with unpolarized OH$(0,j_2=0--2)$ 
at three collision energies. (a) DOH rotational-state-resolved ICSs, summed over all product vibrational states; (b) DOH kinetic energy release spectra. The red annotations assign the KER peaks to the $(v_{\mathrm{OD}},v_b,v_{\mathrm{OH}})=(200)$, $(110)$, and $(100)$ DOH vibrational states, where $v_b$ is the quantum number for bending, for results at the collision energy of 0.32 eV; (c) Total DCSs with all DOH product states summed up.}
\label{fig:rot}
\end{figure}

The DOH rotational-state distributions in Figure~\ref{fig:rot} (a) provide evidence for the spectator behavior of OH rotation. At 0.25 eV, all three initial OH
rotational states produce distributions peaked at $j_{\mathrm{DOH}}=4$. At 0.28 eV, the maximum remains at $j_{\mathrm{DOH}}=4$ for OH$(0,0)$ and
OH$(0,1)$ but shifts to $j_{\mathrm{DOH}}=5$ for OH$(0,2)$. At 0.32 eV, the maximum is located at $j_{\mathrm{DOH}}=5$ for OH$(0,0)$ and at $j_{\mathrm{DOH}}=6$ for the two rotationally excited reactants. Although increasing $j_2$ moves the maximum by one or two quanta, the overall rotational
distribution remains broad and is primarily governed by the increasing collision energy. The initial rotational angular momentum is therefore hardly retained
as DOH product rotation.

The product kinetic energy release (KER) spectra in
Figure~\ref{fig:rot} (b) exhibit a similarly weak dependence on OH rotation. Following previous assignments,\cite{Strazisar2000,Zhao2016} the
principal stripes are associated with the DOH vibrational manifolds
$(v_{\mathrm{OD}},v_b,v_{\mathrm{OH}})=(200)$, $(110)$, and $(100)$, where $v_b$ is the quantum number for bending. They are
located near 0.19, 0.35, and 0.50 eV at $E_c=0.25$ eV and shift to approximately
0.22, 0.37, and 0.53 eV at 0.28 eV and 0.25, 0.41, and 0.57 eV at 0.32 eV.
OH rotation modifies the stripe amplitudes in the same weak, energy-dependent
manner as the total ICS, while leaving their positions and relative spacings
almost unchanged. OH rotational excitation therefore produces no appreciable
change in the product KER spectra.

Figure~\ref{fig:rot} (c) compares the overall DCSs with all DOH product 
states summed up. All three OH rotational states give essentially the same product angular 
distribution. The DCSs are negligible in the forward hemisphere, rise rapidly 
beyond approximately $100^\circ$, and reach their maxima at $180^\circ$.
This common angular dependence indicates that OH rotational excitation does not 
alter the direct rebound abstraction mechanism. Increasing the collision energy 
enhances the cross section and extends the distribution toward side-backward 
angles, but backward scattering remains dominant.

Taken together, these results reveal that OH rotation is also a spectator degree of freedom. In an unpolarized ensemble, rotational excitation leaves the reaction mechanism, total cross section, and product energy disposal essentially unchanged, which is similar to the effect of vibrational excitation of the spectator OH bond.\cite{Zhao2016,GuoJiang2014}

\subsection{Stereodynamic control of the spectator OH bond}

Although OH rotation is dynamically spectator-like in unpolarized collisions, stereodynamic preparation provides an extrinsic means of controlling the spatial alignment of the spectator moiety. By selecting specific magnetic sublevels of the OH rotational states, parallel and perpendicular preparations constrain the OH approach direction without introducing additional energy to the collision system. The resulting alignment effects are much stronger than the weak unpolarized rotational dependence discussed above.

The alignment-resolved ICSs in Table~\ref{tab:ics} reveal a strong stereodynamic preference. For OH$(0,1)$, the ICSs of the parallel configuration are only 28\%, 26\%, and 23\% of the corresponding unpolarized values at 0.25, 0.28, and 0.32 eV, respectively. In contrast, the perpendicular configuration enhances the ICS to 1.34, 1.35, and 1.37 times the unpolarized value. The corresponding perpendicular/parallel ratios are 4.75, 5.18, and 5.96. The alignment dependence is less extreme for OH$(0,2)$. Relative to the unpolarized results, the ICSs of the parallel configuration decrease to 92\%, 82\%, and 76\%, while the ICSs of the perpendicular configuration increase to 1.24, 1.28, and 1.31 times the unpolarized values. The corresponding perpendicular/parallel ratios are 1.35, 1.56, and 1.72. Thus, the perpendicular configuration is favored for both rotational states, but the contrast between the two aligned configurations is substantially greater for $j_2=1$.

The preferred perpendicular geometry reveals the intrinsic stereodynamic effect of the spectator OH moiety. Unlike vibrational or rotational energy enhancement, this effect does not arise from additional internal energy. Instead, it originates from the anisotropy of the interaction potential and its preference for a particular reactant approach, which is relevant to the structure of the transition state, as shown in Figure~\ref{fig:comb-stereo-ts} (c).
The D$^1$--D$^2$--O atoms form a nearly collinear abstraction axis, while the spectator O--H bond lies close to a perpendicular direction. The favored perpendicular preparation is thus consistent with the side-on approach required to reach the transition-state geometry, which explains the enhancement of the reactivity. In contrast, the parallel preparation samples an arrangement that is less compatible with the abstraction
geometry and consequently gives a suppressed reactive cross section.

\begin{figure}[htbp]
\includegraphics{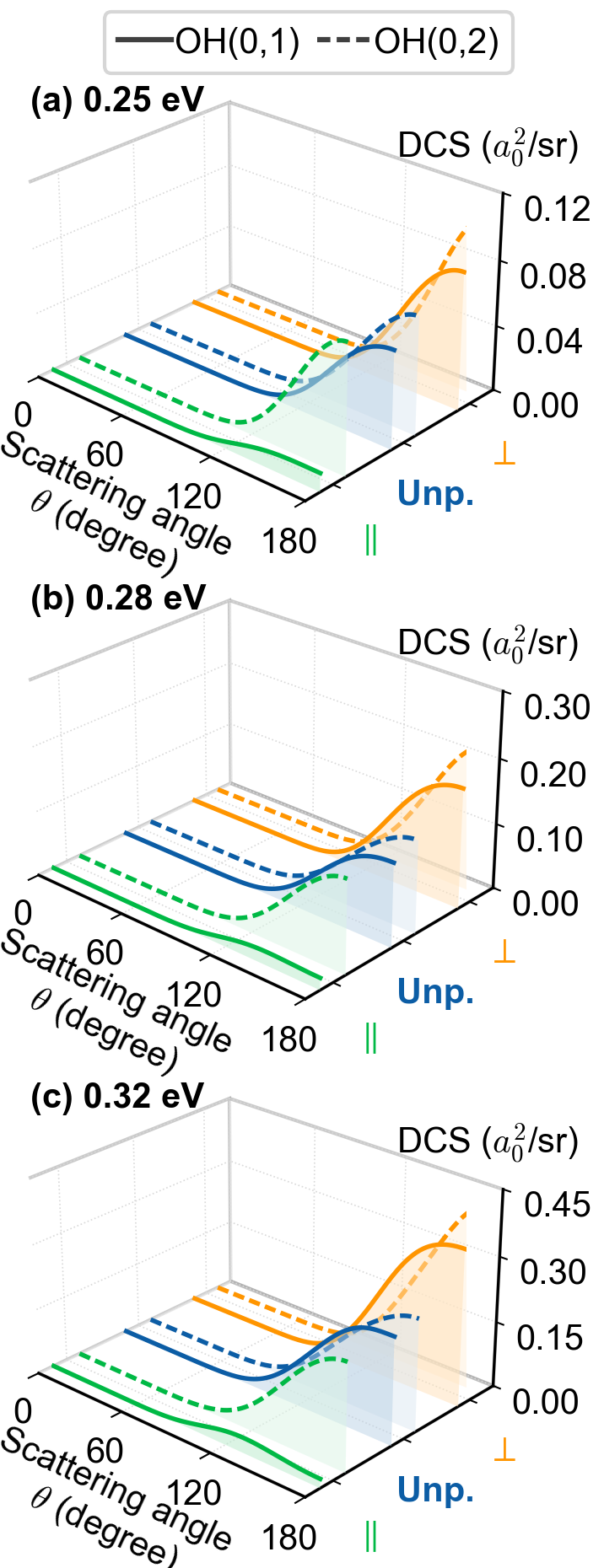}
\caption{Alignment-dependent total DCSs summed over all DOH rovibrational states as a function of the scattering angle for the title reaction at collision energies of (a) 0.25 eV, (b) 0.28 eV, and (c) 0.32 eV. Solid curves correspond to OH$(0,1)$ and dotted curves to OH$(0,2)$. Green, blue, and orange colors represent the parallel ($\parallel$), unpolarized (Unp.), and perpendicular ($\perp$) preparations, respectively.}
\label{fig:stereodcs3ec}
\end{figure}

\begin{figure}[htbp]
\includegraphics{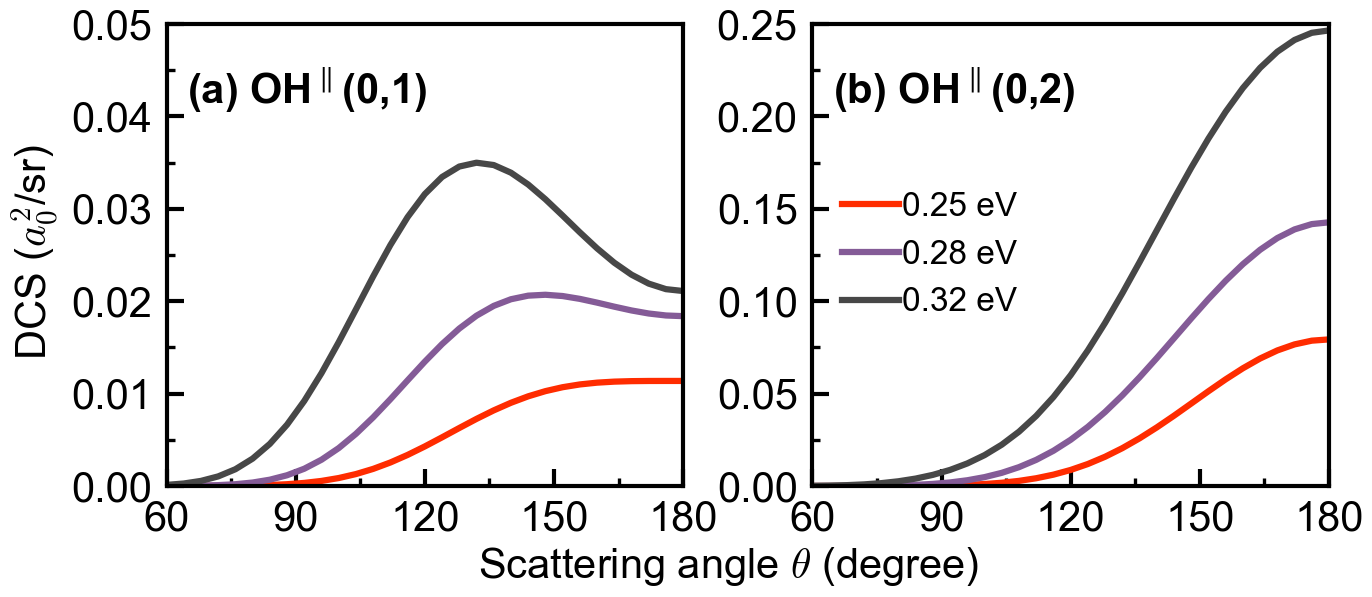}
\includegraphics{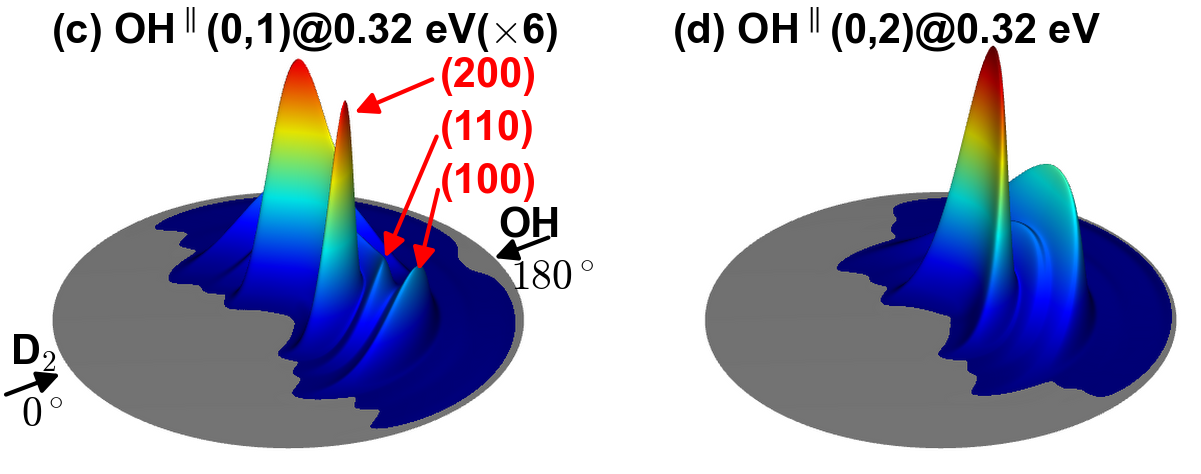}
\caption{Comparison of DCSs for the title reaction with OH$(0,1)$ (left column) and OH$(0,2)$ (right column) in the parallel($\parallel$) configuration. (a)--(b) Total DCSs summed over all DOH rovibrational states as a function of the scattering angle at three collision energies. (c)--(d) Three-dimensional polar plots of the DOH product angular distributions at the collision energy of 0.32 eV, where the radial coordinate is the product translational energy and the polar coordinate is the scattering angle. The vertical scale represents the DCS ($a_0^2$/sr). The black arrows indicate the incident D$_2$ and OH directions. The recoil direction of products DOH is labeled as scattering angles $0^\circ$ and $180^\circ$. The red labels identify the main DOH vibrational manifolds. The scale of the polar map in (c) for OH$(0,1)$ has been multiplied by 6 for comparison with the polar map for OH$(0,2)$. }
\label{fig:stereodcs}
\end{figure}

Furthermore, the DCSs reveal how this stereodynamic control affects the product angular distribution. For the perpendicular OH configuration, the DCSs of both OH$(0,1)$ and OH$(0,2)$ retain the backward-peaked shape of the unpolarized distribution and remain maximal at $180^\circ$, shown as the orange lines in Figure~\ref{fig:stereodcs3ec}. 
For the parallel OH configuration, the same behavior is found for OH$(0,2)$, shown as the green dashed lines in Figure~\ref{fig:stereodcs3ec} and more detailed comparison in Figure~\ref{fig:stereodcs} (b). In contrast, the DCS for OH$(0,1)$ with the parallel configuration is strongly suppressed. Moreover, the peak of the DCS for parallel OH$(0,1)$ is progressively shifted away from the backward direction as the collision energy increases, as shown in Figure~\ref{fig:stereodcs} (a). Its maximum moves from approximately $176^\circ$ at 0.25 eV to $147^\circ$ at 0.28 eV and to $132^\circ$ at 0.32 eV. Thus, parallel preparation suppresses reactivity and shifts the products toward side-backward scattering angles for OH$(0,1)$, while it only changes the magnitude of the OH$(0,2)$ DCS without appreciably modifying the angular distribution. This contrast is clearly displayed by the three-dimensional polar plots of the product angular distribution at the collision energy of 0.32 eV in Figure~\ref{fig:stereodcs} (c) and (d).

A comparison at a fixed collision configuration reveals the much stronger extrinsic alignment effect compared to  the weak rotational effect (see Table~\ref{tab:ics}). The spectator nature of rotation is revealed by the near-unity OH$(0,2)$/OH$(0,1)$ ICS ratios for the unpolarized preparations, which change from 1.11 at 0.25 eV to 1.01 at 0.28 eV and 0.95 at 0.32 eV. The corresponding ratios for the perpendicular configuration are also close to unity: 1.03, 0.96, and 0.90. Both rotational states remain backward peaked in this alignment.
Thus, changing the OH rotational state has only a minor effect in unpolarized or perpendicular configurations. The effect of the extrinsic preparation is clearly noticeable only for the parallel configuration, where the OH$(0,2)$/OH$(0,1)$ ICS ratios are 3.65, 3.20, and 3.13. Therefore, the spectator behavior of OH rotation in unpolarized and perpendicular configurations is considerably modified when a specific parallel configuration is prepared, leading to smaller cross sections. The product KER spectra (Figure~S2) and three-dimensional polar plots of the product angular distributions (Figures~S3 and S4) in the~Supporting information support the same conclusion.

\subsection{Angular peak shift of parallel OH$(0,1)$ DCSs: Partial-wave origin}

\begin{figure}[htbp]
\includegraphics{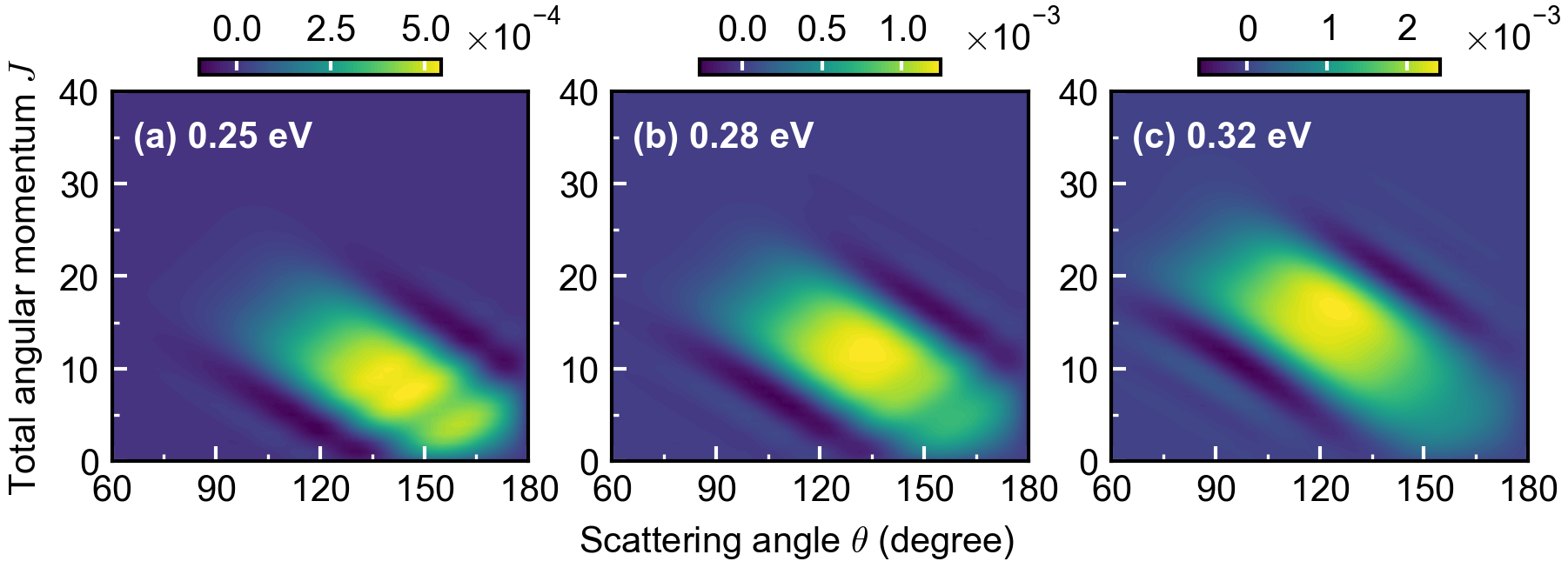}
\includegraphics{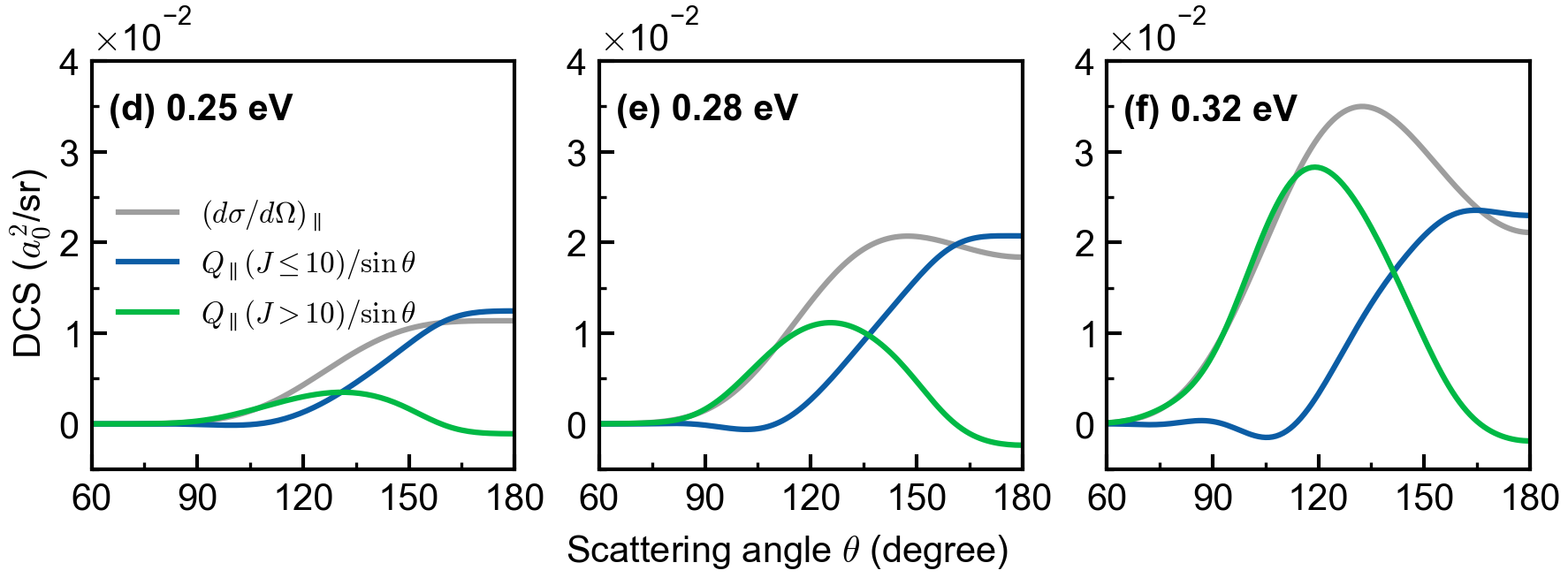}
\caption[Quantum generalized deflection functions and partial-wave contributions to aligned DCSs]
{Partial-wave origin of the angular peak shift in DCSs for the parallel($\parallel$) preparation of OH$(0,1)$ at three collision energies. (a)--(c) QM GDFs summed over all DOH rovibrational states and (d)--(f) coherent contributions of the $J\leq10$ and $J>10$ partial wave intervals to the total DCS. 
$(\frac{\sigma}{d\Omega})_\parallel$ is the total DCS for parallel alignment.}
\label{fig:gdf-dcsjtot1}
\end{figure}

The energy-dependent side-backward shift of the parallel OH$(0,1)$ DCS can be rationalized by the QM GDFs in Figure~\ref{fig:gdf-dcsjtot1} (a)--(c), which display a diagonal stripe. The low total angular momenta $J$ contribute mainly to backward scattering, whereas the contribution from high $J$ shifts the intensity toward the sideways direction. This correlation between $J$ (impact parameter) and deflection angle is characteristic of the direct rebound reaction mechanism. The stripes that alternate between positive and negative values arise from constructive and destructive partial-wave interference, respectively.

For the parallel preparation of OH$(0,1)$ at 0.25 eV, the strongest backward contribution arises mainly from $J<10$. As the collision energy increases, the reactive stripe extends toward $J\simeq10$--20 and its peak moves from the backward limit to approximately $120^\circ$--$150^\circ$. For parallel OH$(0,2)$, Figure~S5 (see~Supporting information) shows that the QM GDF density at the backward limit remains dominated by the lowest partial waves at all collision energies. This difference accounts for the energy-dependent side-backward maximum of OH$(0,1)$ and the persistent backward maximum of OH$(0,2)$.

The partial-wave decomposition in Figure~\ref{fig:gdf-dcsjtot1} (d)--(f) shows this change quantitatively. For OH$(0,1)$, the $J\leq10$ contribution establishes the backward edge at 0.25 eV, whereas the $J>10$ contribution peaks near $140^\circ$. At 0.28 eV, the $J>10$ contribution peaks at $130^\circ$ while the low-$J$ components still dominate. At 0.32 eV, the $J>10$ contribution exceeds the $J\leq10$ contribution and peaks near $120^\circ$. Consequently, the coherent superposition of the two intervals of partial waves shifts the maximum of the total DCS to $132^\circ$. 

For OH$(0,2)$, the low-$J$ term remains maximal at every collision energy as shown in Figure~S6 in the~Supporting information. 
Therefore, it does not alter the backward maximum of the overall DCS. The negative portions in the partial-wave contributions arise from destructive interference between the retained partial waves and those outside the selected interval.

\subsection{Suppression of parallel OH$(0,1)$ DCSs: Polarization origin}
\begin{figure}[htbp]
\includegraphics{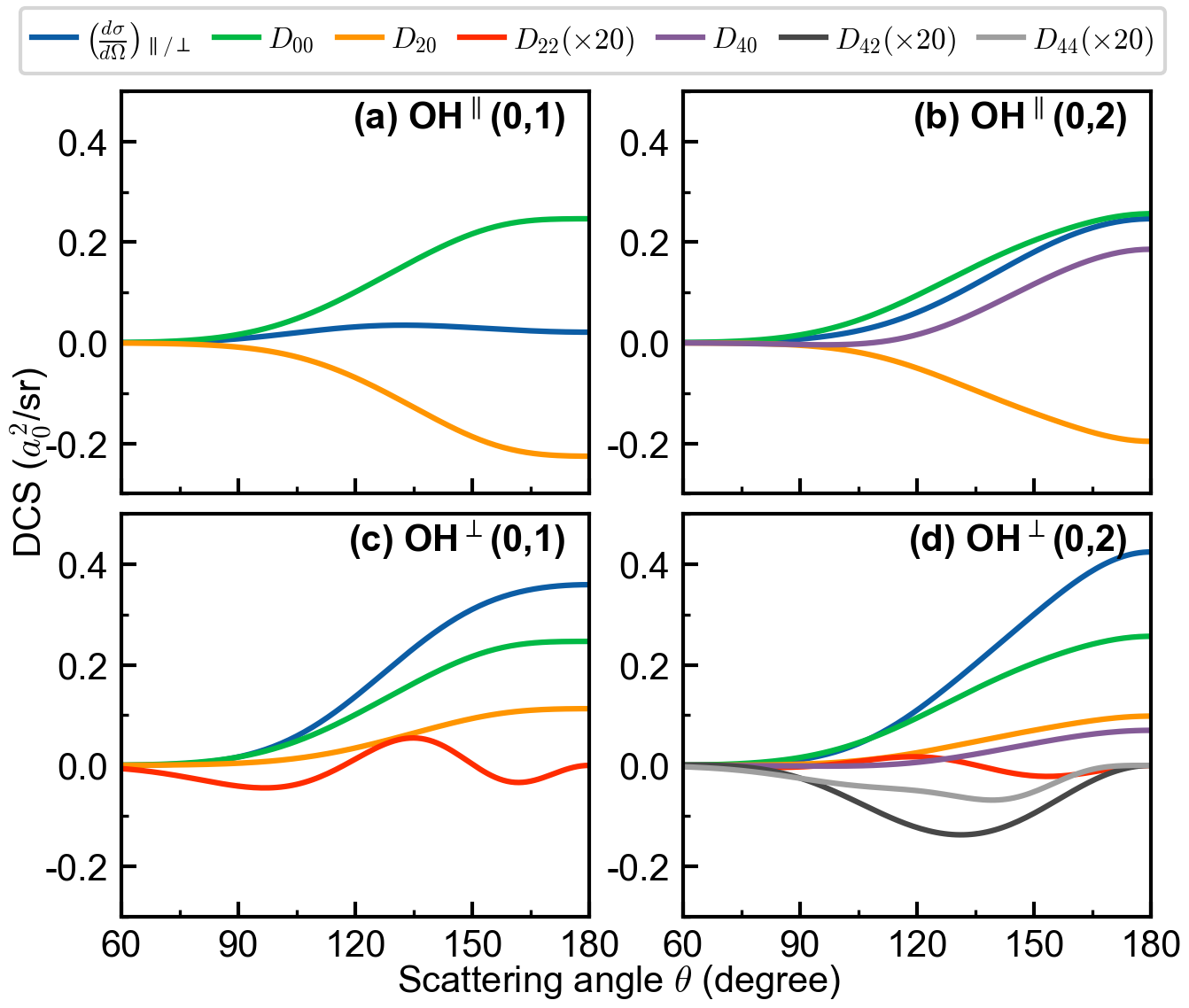}
\includegraphics{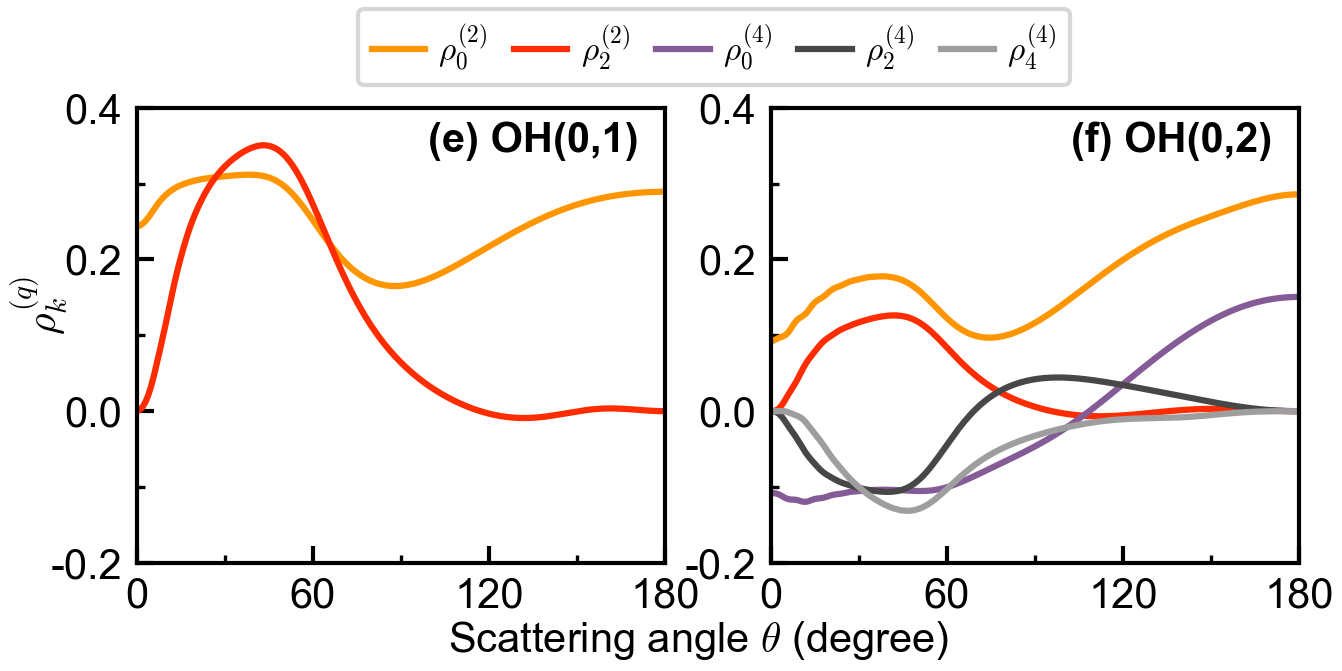}
\caption{The polarization components and the intrinsic renormalized PDDCS used to interpret the polarization origin of the DCS suppression. Left column is for OH$(0,1)$ and right column is for OH$(0,2)$. (a)--(d) Polarization-moment
contributions $D_{kq}(\theta)$, summed over all DOH rovibrational states, to the total DCS for OH$(0,1)$ (a)(c) and OH$(0,2)$ (b)(d) at the parallel($\parallel$) (a)(b) and perpendicular($\perp$) (c)(d) configurations at a collision energy of 0.32 eV. For $q\neq 0$, components with $+q$ and $-q$ are identical, so $D_{kq}$ with absolute $q$ is used to denote both of them. Note that $\left(\frac{d\sigma}{d\Omega}\right)_{\parallel/\perp}$ is alignment-specific DCS for the parallel and perpendicular configurations and $D_{00}$ is the unpolarized DCS. (e)--(f) Intrinsic renormalized PDDCSs summed over all DOH rovibrational states for OH$(0,1)$ (e) and OH$(0,2)$ (f) at the collision energy of 0.32 eV. 
}
\label{fig:dcsqk}
\end{figure}
The suppression of parallel OH$(0,1)$ DCSs can be analyzed quantitatively from the polarization components, $D_{kq}(\theta|\vartheta,\phi)$, the intrinsic normalized PDDCS $\rho_q^{(k)}(\theta)$, the intrinsic unnormalized PDDCS $U_q^{(k)}(\theta)$, as well as the helicity-resolved $I_{KK}(\theta)$ components.  
Since the 0.32 eV case exhibits the largest alignment contrast, we choose this representative energy in the discussion below. Detailed results for all three collision energies are included in Figures~S7--S9 in the~Supporting information. 

For the parallel configuration, only the $K=0$ helicity component exists in the initial reactant state, and only the $q=0$ terms show up in the sum in Eq.~(\ref{eq:DCSpolexp}). 
For OH$(0,1)$, only ranks $k=0$ and $2$ contribute, so the total DCS is the sum of $D_{00}$ and $D_{20}$, shown as the green and orange lines in Figure~\ref{fig:dcsqk}(a), respectively. Both terms peak in the backward region but have opposite signs. At $180^\circ$, the magnitude of the negative quadrupole contribution $D_{20}$ reaches $91\%$ of the positive monopole contribution $D_{00}$, causing substantial cancellation and strongly suppressing the backward signal in the total DCS (blue line).
For OH$(0,2)$, ranks $k=0$, $2$, and $4$ contribute, shown in Figure~\ref{fig:dcsqk}(b). The additional hexadecapole term $D_{40}$ is positive and partly compensates for the negative $D_{20}$ contribution, leaving the total DCS close to $D_{00}$.  

For the perpendicular configuration, as shown in Figure~\ref{fig:dcsqk} (c) and (d), $D_{20}$ is instead positive for both OH rotational states and adds constructively to $D_{00}$, thereby enhancing the DCS relative to that for unpolarized reactants.
This sign reversal follows directly from the definition in Eq.~(\ref{eq:DCSpol}), $D_{20}(\theta|\vartheta,\phi)=-\sqrt{10}[U_0^{(2)}(\theta)]^*C_{20}(\vartheta,\phi)$.
The two configurations share the same intrinsic factor $[U_0^{(2)}(\theta)]^*$, whereas their alignment-control factors have opposite signs: $C_{20}(0,0)>0$ for parallel alignment and $C_{20}(\pi/2,0)<0$ for perpendicular alignment.

The above analysis shows that the $D_{kq}(\theta|\vartheta,\phi)$ term is determined by both the extrinsic alignment-control term $C_{kq}(\vartheta,\phi)$ and the intrinsic reaction property term $[U_q^{(k)}(\theta)]^*$. The latter is the intrinsic \textit{unnormalized} PDDCS and describes only the dependence of the DCS on the polarization of the reactants. The intrinsic \textit{renormalized} PDDCSs, $\rho_{q}^{(k)}(\theta)={U_q^{(k)}(\theta)}/{U_0^{(0)}(\theta)}$, further characterize the reactivity of polarized reactants relative to that of unpolarized reactants, as well as the sensitivity of the reaction to polarization effects.
As shown in Figure~\ref{fig:dcsqk}(e) and (f), for both OH$(0,1)$ and OH$(0,2)$, $\rho_0^{(2)}$ dominates the backward hemisphere and reaches approximately $1/3$ at $180^\circ$, whereas $\rho_2^{(2)}$ is more pronounced at forward and sideways angles and approaches zero toward $180^\circ$. The additional hexadecapole terms for OH$(0,2)$ are smaller. $\rho_0^{(4)}$ changes from negative to positive with increasing scattering angle, while $\rho_2^{(4)}$ and $\rho_4^{(4)}$ are concentrated mainly in the forward--sideways region. Their forward-angle values have limited influence on the scattering distributions because the unpolarized DCS is small in that region, shown as blue lines in Figure~\ref{fig:stereodcs3ec}. The persistence of a positive and dominant $\rho_0^{(2)}$ demonstrates that quadrupole polarization controls the leading intrinsic polarization response for both rotational states.

\begin{figure}[htbp]
\includegraphics{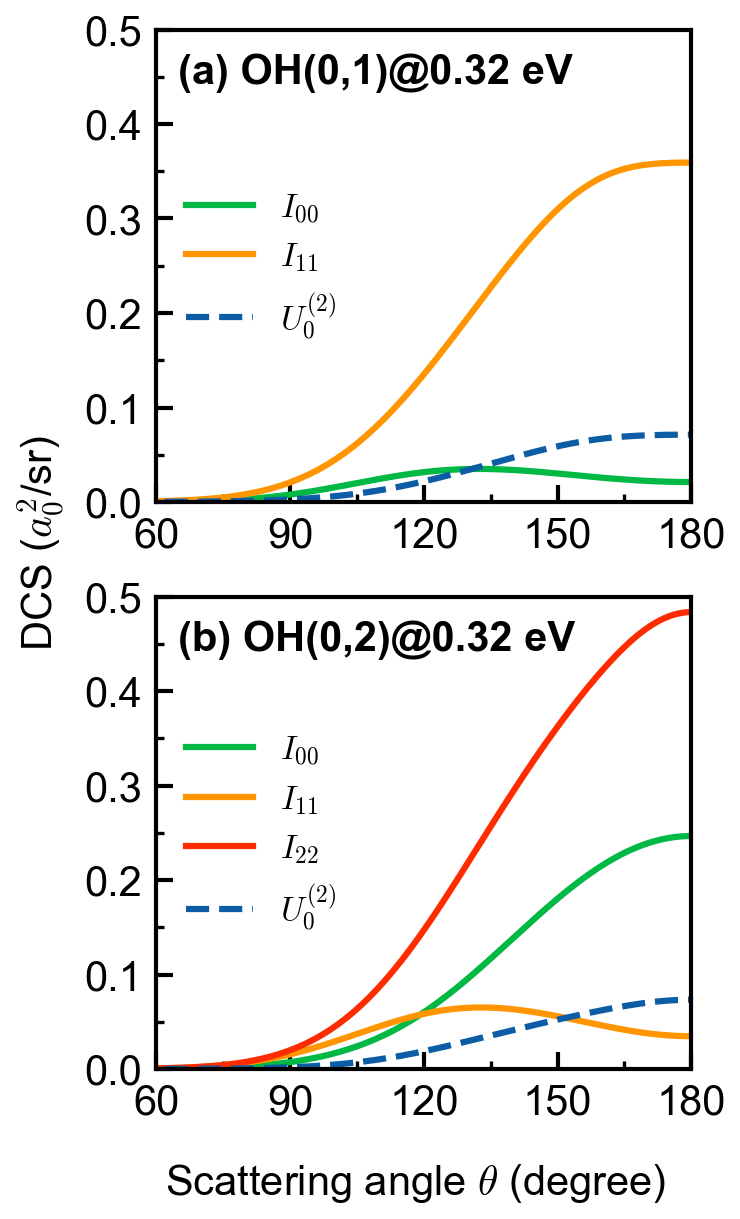}
\caption{Helicity-resolved components $I_{KK}$ of the DCS for the title
reaction with (a) OH$(0,1)$ and (b) OH$(0,2)$ at a collision energy of
0.32 eV, as well as the intrinsic unnormalized PDDCSs
$[U_q^{(k)}(\theta)]^*$.}
\label{fig:dcsikk}
\end{figure}

A helicity-resolved analysis can link the positive sign of $U_0^{(2)}(\theta)$ (blue dashed lines in Figure~\ref{fig:dcsikk}) to the underlying reaction mechanism. 
Using the Clebsch--Gordan coefficients in Eq.~(\ref{eq:s20}) and the symmetry $I_{-K-K}=I_{KK}$ from Eq.~(\ref{eq:ikk}), we obtain
\begin{equation}
U_0^{(2)}(\theta)=\frac{1}{3}\sqrt{\frac{2}{5}}
\left(I_{11}-I_{00}\right)
\end{equation}
for OH$(0,1)$ and
\begin{equation}
U_0^{(2)}(\theta)=\frac{1}{5}\sqrt{\frac{2}{7}}
\left(2I_{22}-I_{11}-I_{00}\right)
\end{equation}
for OH$(0,2)$. Because $I_{KK}\geq 0$, positive $U_0^{(2)}$ requires $I_{11}>I_{00}$ for OH$(0,1)$ and $2I_{22}>I_{11}+I_{00}$ for OH$(0,2)$. The helicity-resolved components in Figure~\ref{fig:dcsikk} further show the ordering $I_{22}>I_{00}>I_{11}$ for OH$(0,2)$ in the backward region. These preferences indicate that side-on encounters, associated with larger $|K|$, are more favorable for reaction. This interpretation agrees with the transition-state geometry in Figure~\ref{fig:comb-stereo-ts}(c), where the nearly collinear D$^1$--D$^2$--O abstraction axis is approximately perpendicular to the spectator O--H bond. Nevertheless, the sideways-directed $I_{00}$ component of $U_0^{(2)}(\theta)$ in Figure~\ref{fig:dcsikk} (a) is very surprising for this abstraction reaction.

The physical origin of the sideways-directed $I_{00}(\theta)$ contribution can be clarified through its direct relationship with the parallel OH preparation. With D$_2$($j_1$=0), the parallel OH preparation contains only the $K=0$ entrance helicity component. Consequently, the parallel DCS is identical to $I_{00}$ (see section I.4. in the~Supporting information).
Moreover, the sum of the QM GDFs (defined in Eq.~(\ref{eq:gdf})) over $J$ yields $\sin\theta\,I_{00}(\theta)$.
Thus, apart from the factor $\sin\theta$, the GDF of parallel OH provides a coherent $J$-resolved decomposition of $I_{00}$ and retains interference between different total angular momenta.

This relationship connects the surprising angular dependence of $I_{00}$ directly to the partial waves identified for parallel OH$(0,1)$. The $K=0$ channel preferentially samples more head-on approach geometries, which are poorly matched to the transition-state geometry. This geometric mismatch makes the low-$J$ (small-impact-parameter) collisions that ordinarily favor direct backward rebound less efficient. The residual $K=0$ reactive flux therefore receives a larger relative contribution from higher-$J$ partial waves, which correspond to larger impact parameters and preferentially produce side-backward scattering. Consistent with this picture, the low-$J$ contribution to the parallel OH$(0,1)$ DCS retains a backward edge, whereas the $J>10$ contribution becomes increasingly important at side-backward angles as the collision energy increases. The sideways-directed $I_{00}$ component and the energy-dependent shift of the parallel DCS maximum are thus two manifestations of the same helicity-specific redistribution of partial-wave contributions, rather than evidence for a separate reaction mechanism.

The predominantly backward-scattered DCS for unpolarized reactants does not contradict this interpretation. The unpolarized preparation also includes the high-$|K|$ helicity channels, which sample side-on geometries that are more compatible with the transition state and exhibit substantially higher reactivity. For OH$(0,1)$, the dominant backward contribution from $I_{11}$ outweighs and masks the weaker sideways-directed $I_{00}$ contribution, thereby producing both the positive $U_0^{(2)}(\theta)$ and the backward-peaked DCS. Perpendicular alignment enhances the contributions from these favorable high-$|K|$ channels, whereas parallel alignment isolates the geometrically unfavorable $K=0$ channel. Alignment therefore changes the weights of helicity channels with distinct alignment requirements and partial-wave compositions, enabling the spectator OH bond to control both the total reactivity and the product angular distribution without altering the O--H bond itself.

In contrast, a negative $U_0^{(2)}(\theta)/U_0^{(0)}(\theta)$ has been reported in
the stereodynamic studies of the H + HD$(v=1,j=2)\rightarrow\mathrm{H_2}+\mathrm{D}$
reaction,\cite{Wang2023HHD} which shows a collinear transition-state geometry and prefers a head-on collision. A negative $U_0^{(2)}(\theta)/U_0^{(0)}(\theta)$ was also reported in the F + HD($v=0,j=1$) reaction,\cite{aldegunde_stereodynamics_2011} which features a tilted transition-state geometry. Unlike these examples, the present work aligns the nonreactive OH spectator moiety rather than a reactive bond.  


Finally, Figure~\ref{fig:dcsikk} clarifies the weaker alignment contrast
for OH$(0,2)$. For OH$(0,1)$, the reactivity of the $K=0$ channel is
strongly suppressed relative to that of the $K=1$ channel, producing a
large difference between perpendicular and parallel alignment. For
OH$(0,2)$, $I_{22}$ dominates, but $I_{00}$ remains larger than $I_{11}$,
so the suppression for parallel alignment is less severer. 
In addition, the low reactivity of the $K=1$ channel indicates that the reaction is hindered when the OH bond axis is preferentially oriented at intermediate angles (around $45^\circ$) with respect to the relative velocity for OH(0,2). Accordingly, an X-SARP preparation selecting $K=\pm1$ is expected to yield substantially reduced reactivity for OH$(0,2)$.

\section{Conclusions}

In summary, we have reported full-dimensional state-to-state adiabatic quantum scattering calculations for the D$_2(v_1=0,j_1=0)$+OH$(v_2=0,j_2=0,1,2)\rightarrow$ D+DOH reaction at collision energies of 0.25, 0.28, and 0.32 eV, providing the first demonstration of rotational effects and alignment control of a spectator bond in a polyatomic reaction. In contrast to previous stereodynamical studies that aligned the reactive bond of triatomic systems, here the spatial orientation of the nonreactive O--H bond is controlled, extending stereodynamic control from the reaction coordinate itself to a spectator moiety.

For unpolarized preparations, OH rotational excitation leaves the reaction essentially unchanged. The total ICS varies only weakly with $j_2$, while the backward-peaked DCS, the principal DOH vibrational manifolds, and the broad DOH rotational distribution are preserved. OH rotation thus behaves as a genuine spectator mode, complementing the spectator character of the O--H vibration and completing the spectator picture of the OH moiety in polyatomic hydrogen abstraction.

In contrast, alignment of the OH spectator bond has a pronounced stereodynamic effect, especially for OH$(0,1)$. Perpendicular alignment, which matches the side-on approach required by the transition state geometry of the O--H bond perpendicular to the collinear D$^1$--D$^2$--O abstraction axis, enhances the OH$(0,1)$ ICS by a factor of 1.34-1.37. 
Parallel alignment, on the other hand, reduces it to 0.23-0.28 of the unpolarized value and shifts the DCS maximum from the backward limit toward side-backward angles as the collision energy increases. For OH$(0,2)$, the contrast is weaker and both aligned distributions remain backward peaked. 
Since these effects arise at fixed internal energy, the alignment of the spectator moiety alone can gate reactive access to the transition state without altering the reaction pathway.

More detailed polarization-moment analysis and helicity-resolved analysis elucidate the origin of the DCS depression in the backward direction.  For parallel OH$(0,1)$ at 0.32 eV, the negative quadrupole term $D_{20}$ cancels 91\% of $D_{00}$ at $180^\circ$, whereas for OH$(0,2)$, constructive $D_{40}$ interference partly offsets this suppression and preserves the backward peak. The positive intrinsic quadrupole PDDCS and helicity-resolved components reveal preferential reactivity of high-$|K|$ side-on channels, consistent with the approximately perpendicular transition-state geometry. Because parallel preparation isolates $K=0$, its DCS equals $I_{00}$ and its GDF provides a coherent $J$-resolved decomposition of $I_{00}$. The unfavorable head-on $K=0$ geometry reduces low-$J$ backward rebound and increases the relative contribution of higher-$J$ partial waves that produce side-backward scattering, accounting for both the sideways $I_{00}$ and the energy-dependent DCS peak shift. These results connect polarization moments, helicity preferences, partial-wave composition, and transition-state geometry, providing a framework for interpreting stereodynamic control in more complex reactions.

Finally, these findings highlight the particular promise of polyatomic reaction systems for stereodynamical studies. Polyatomic reactions account for a large part of chemically, atmospherically, and biologically relevant processes, but their high dimensionality has so far limited most detailed state-to-state stereodynamical studies to triatomic systems. Spectator bonds are a generic feature of polyatomic reactions, and the present results suggest that such nominally inert degrees of freedom may offer additional means of stereodynamic control. We therefore hope that this work will encourage further experimental and theoretical exploration of spectator-bond stereodynamics in increasingly complex reaction systems.

\section*{Associated Content}
\subsection*{Supporting information}\label{sec:si}
The following file is available free of charge.
\begin{itemize}
  \item SI.pdf: Additional theoretical methods and results.
\end{itemize}

\section*{Author Information}
\subsection*{Corresponding Author}
\subsection*{Authors}
\subsection*{Notes}
The authors declare no competing financial interest.

\section*{Acknowledgements}
This work was supported by the National Natural Science Foundation of China (22241301 and 22573045), 
the Guangdong Innovative and Entrepreneurial Research Team Program (2023ZT10Y058), 
the open fund (SKLMRD-K202623) of the state key laboratory of chemical reaction dynamics in DICP, CAS,
the Spanish Ministry of Science, Innovation and Universities (Grant No. PID2024-155352NB-C21/C22),
and the Grant No. PID2023-147215NB-I00 funded by MICIU/AEI/10.13039/501100011033 and by FEDER, UE.
We gratefully acknowledge the computing time supported by the Center for Computational Science and Engineering at the Southern University of Science and Technology and the Greater Bay Area Institute of HPC-AI Co-Driven Innovation.
\bibliography{references}

@article{Strazisar2000,
  author = {Strazisar, Brian R. and Lin, C. and Davis, H. Floyd},
  title = {Mode-specific energy disposal in the four-atom reaction {OH} + {D}$_2$},
  journal = {Science},
  volume = {290},
  pages = {958--961},
  year = {2000},
  doi = {10.1126/science.290.5493.958}
}

@book{Levine2005,
  author = {Levine, Raphael D.},
  title = {Molecular Reaction Dynamics},
  publisher = {Cambridge University Press},
  address = {Cambridge},
  year = {2005},
  doi = {10.1017/CBO9780511614125}
}

@article{Xiao2011,
  author = {Xiao, Chunlei and Xu, Xin and Liu, Shu and Wang, Tao and Dong, Wenrui and Yang, Tiangang and Sun, Zhigang and Dai, Dongxu and Xu, Xueming and Zhang, Dong H. and Yang, Xueming},
  title = {Experimental and theoretical differential cross sections for a four-atom reaction: {HD} + {OH} $\rightarrow$ {H}$_2${O} + {D}},
  journal = {Science},
  volume = {333},
  pages = {440--442},
  year = {2011},
  doi = {10.1126/science.1205770}
}

@article{Liu2012FD,
  author = {Liu, Shu and Xiao, Chunlei and Wang, Tao and Chen, Jun and Yang, Tiangang and Xu, Xin and Zhang, Dong H. and Yang, Xueming},
  title = {The dynamics of the {D}$_2$+{OH}$\rightarrow${DOH}+{D} reaction: A combined theoretical and experimental study},
  journal = {Faraday Discuss.},
  volume = {157},
  pages = {101--111},
  year = {2012},
  doi = {10.1039/C2FD20018J}
}

@article{Cvitas2011,
  author = {Cvita{\v{s}}, Marko T. and Althorpe, Stuart C.},
  title = {State-to-state reactive scattering in six dimensions using reactant-product decoupling: {OH} + {H}$_2\rightarrow$ {H}$_2${O} + {H} ($J=0$)},
  journal = {J. Chem. Phys.},
  volume = {134},
  pages = {024309},
  year = {2011},
  doi = {10.1063/1.3525541}
}

@article{Chen2013PES,
  author = {Chen, Jun and Xu, Xin and Xu, Xueming and Zhang, Dong H.},
  title = {A global potential energy surface for the {H}$_2$ + {OH} $\leftrightarrow$ {H}$_2${O} + {H} reaction using neural networks},
  journal = {J. Chem. Phys.},
  volume = {138},
  pages = {154301},
  year = {2013},
  doi = {10.1063/1.4801658}
}

@article{Zhao2014SMatrix,
  author = {Zhao, Bin and Sun, Zhigang and Guo, Hua},
  title = {Calculation of the state-to-state {S}-matrix for tetra-atomic reactions with transition-state wave packets: {H}$_2$/{D}$_2$ + {OH} $\rightarrow$ {H}/{D} + {H}$_2${O}/{DOH}},
  journal = {J. Chem. Phys.},
  volume = {141},
  pages = {154112},
  year = {2014},
  doi = {10.1063/1.4898100}
}

@article{Zhao2016,
  author = {Zhao, Bin and Sun, Zhigang and Guo, Hua},
  title = {State-to-state differential cross sections for {D}$_2$ + {OH} $\rightarrow$ {D} + {DOH} reaction: Influence of vibrational excitation of {OH} reactant},
  journal = {J. Chem. Phys.},
  volume = {145},
  pages = {134308},
  year = {2016},
  doi = {10.1063/1.4964322}
}

@article{GuoLiu2016,
  author = {Guo, Hua and Liu, Kopin},
  title = {Control of chemical reactivity by transition-state and beyond},
  journal = {Chem. Sci.},
  volume = {7},
  number = {7},
  pages = {3992--4003},
  year = {2016},
  doi = {10.1039/C6SC01066K}
}

@article{OrrEwingZare1994,
  author = {Orr-Ewing, Andrew J. and Zare, Richard N.},
  title = {Orientation and alignment of reaction products},
  journal = {Annu. Rev. Phys. Chem.},
  volume = {45},
  pages = {315--366},
  year = {1994},
  doi = {10.1146/annurev.pc.45.100194.001531}
}

@article{Li2020,
  author = {Li, Jun and Zhao, Bin and Xie, Daiqian and Guo, Hua},
  title = {Advances and new challenges to bimolecular reaction dynamics theory},
  journal = {J. Phys. Chem. Lett.},
  volume = {11},
  pages = {8844--8860},
  year = {2020},
  doi = {10.1021/acs.jpclett.0c02501}
}

@article{ZhaoGuo2017,
  author = {Zhao, Bin and Guo, Hua},
  title = {State-to-state quantum reactive scattering in four-atom systems},
  journal = {WIREs Comput. Mol. Sci.},
  volume = {7},
  pages = {e1301},
  year = {2017},
  doi = {10.1002/wcms.1301}
}

@article{Peng1998FD,
  author = {Peng, Tong and Zhu, Wei and Wang, Dunyou and Zhang, John Z. H.},
  title = {Reactant-product decoupling approach to state-to-state dynamics calculation for bimolecular reaction and unimolecular fragmentation},
  journal = {Faraday Discuss.},
  volume = {110},
  pages = {159--167},
  year = {1998},
  doi = {10.1039/a800808f}
}

@article{GuoJiang2014,
  author = {Guo, Hua and Jiang, Bin},
  title = {The sudden vector projection model for reactivity: Mode specificity and bond selectivity made simple},
  journal = {Acc. Chem. Res.},
  volume = {47},
  pages = {3679--3685},
  year = {2014},
  doi = {10.1021/ar500350f}
}

@article{JiangGuo2013,
  author = {Jiang, Bin and Guo, Hua},
  title = {Control of mode/bond selectivity and product energy disposal by the transition state: {X} + {H}$_2${O} ({X}={H}, {F}, {O}($^3P$), and {Cl}) reactions},
  journal = {J. Am. Chem. Soc.},
  volume = {135},
  pages = {15251--15256},
  year = {2013},
  doi = {10.1021/ja408422y}
}

@article{Zhao2015JACS,
  author = {Zhao, Bin and Sun, Zhigang and Guo, Hua},
  title = {State-to-state mode specificity: Energy sequestration and flow gated by transition state},
  journal = {J. Am. Chem. Soc.},
  volume = {137},
  pages = {15964--15970},
  year = {2015},
  doi = {10.1021/jacs.5b11404}
}

@article{Li2015JPCA,
  author = {Li, Jun and Jiang, Bin and Song, Hongwei and Ma, Jianyi and Zhao, Bin and Dawes, Richard and Guo, Hua},
  title = {From ab initio potential energy surfaces to state-resolved reactivities: {X} + {H}$_2${O} $\leftrightarrow$ {HX} + {OH} [{X}={F}, {Cl}, and {O}($^3P$)] reactions},
  journal = {J. Phys. Chem. A},
  volume = {119},
  pages = {4667--4687},
  year = {2015},
  doi = {10.1021/acs.jpca.5b02510}
}

@article{Liu2020Spectator,
  author = {Liu, Yang and Song, Hongwei and Xie, Daiqian and Li, Jun and Guo, Hua},
  title = {Mode Specificity in the {OH} + {HO}$_2$ $\rightarrow$ {H}$_2${O} + {O}$_2$ Reaction: Enhancement of Reactivity by Exciting a Spectator Mode},
  journal = {J. Am. Chem. Soc.},
  volume = {142},
  pages = {3331--3336},
  year = {2020},
  doi = {10.1021/jacs.9b12467}
}

@article{Stei2018Spectator,
  author = {Stei, Martin and Carrascosa, Eduardo and D{\"o}rfler, Alexander and Meyer, Jennifer and Olasz, Bal{\'a}zs and Czak{\'o}, G{\'a}bor and Li, Anyang and Guo, Hua and Wester, Roland},
  title = {Stretching vibration is a spectator in nucleophilic substitution},
  journal = {Sci. Adv.},
  volume = {4},
  number = {7},
  pages = {eaas9544},
  year = {2018},
  doi = {10.1126/sciadv.aas9544}
}

@article{Michaelsen2020Spectator,
  author = {Michaelsen, Tim and Bastian, Bj{\"o}rn and Ayasli, Atilay and Str{\"u}bin, Patrick and Meyer, Jennifer and Wester, Roland},
  title = {Influence of Vibrational Excitation on the Reaction of {F}$^-$ with {CH}$_3${I}: Spectator Mode Behavior, Enhancement, and Suppression},
  journal = {J. Phys. Chem. Lett.},
  volume = {11},
  number = {11},
  pages = {4331--4336},
  year = {2020},
  doi = {10.1021/acs.jpclett.0c01095}
}

@article{Jambrina2019PCCP,
  author = {Jambrina, P. G. and Men{\'e}ndez, M. and Zanchet, A. and Garc{\'i}a, E. and Aoiz, F. J.},
  title = {How reactant polarization can be used to change the effect of interference on reactive collisions},
  journal = {Phys. Chem. Chem. Phys.},
  volume = {21},
  number = {26},
  pages = {14012--14022},
  year = {2019},
  doi = {10.1039/C8CP06892E}
}

@article{deMiranda_Aoiz1999,
	author = {de Miranda, Marcelo P. and Aoiz, F. J. and Ba\~nares, Luis and R\'abanos, V. S\'aez},
	title = {A unified quantal and classical description of the stereodynamics of elementary chemical reactions: State-resolved $k-k'-j'$ vector correlation for the H + D$_2(v=0, j=0)$ reaction},
	journal = {J. Chem. Phys},
	volume = {111},
	number = {12},
	pages = {5368-5383},
	year = {1999},
	doi = {10.1063/1.479797},
}

@article{Aldegunde2005Polar,
  author = {Aldegunde, Jes{\'u}s and de Miranda, Marcelo P. and Haigh, James M. and Kendrick, Brian K. and S{\'a}ez-R{\'a}banos, V. and Aoiz, F. Javier},
  title = {How reactants polarization can be used to change and unravel chemical reactivity},
  journal = {J. Phys. Chem. A},
  volume = {109},
  number = {28},
  pages = {6200--6217},
  year = {2005},
  doi = {10.1021/jp0512208}
}

@article{Aldegunde2008Limits,
  author = {Aldegunde, Jes{\'u}s and Aoiz, F. Javier and de Miranda, Marcelo P.},
  title = {Quantum mechanical limits to the control of atom--diatom chemical reactions through the polarisation of the reactants},
  journal = {Phys. Chem. Chem. Phys.},
  volume = {10},
  number = {8},
  pages = {1139--1150},
  year = {2008},
  doi = {10.1039/B716482C}
}

@article{Jambrina2016Rotation,
  author = {Jambrina, P. G. and Aldegunde, J. and Aoiz, F. J. and Sneha, M. and Zare, R. N.},
  title = {Effects of reagent rotation on interferences in the product angular distributions of chemical reactions},
  journal = {Chem. Sci.},
  volume = {7},
  number = {1},
  pages = {642--649},
  year = {2016},
  doi = {10.1039/C5SC03373J}
}

@article{Jiao2022Rotation,
  author = {Jiao, Zhirun and Wang, Heilong and Li, Yu and Zhang, Hongtao and Xiao, Chunlei and Yang, Xueming},
  title = {Effects of single quantum rotational excitation on reaction of F + D$_2$ at collision energies between 44 and 164 cm$^{-1}$},
  journal = {Chin. J. Chem. Phys.},
  volume = {35},
  number = {2},
  pages = {263--269},
  year = {2022},
  doi = {10.1063/1674-0068/cjcp2201002}
}

@article{Xu2024OHClRotation,
  author = {Xu, Xin and Chen, Jun and Liu, Shu and Zhang, Dong H.},
  title = {Effects of reagent rotational excitation on OH + HCl $\rightarrow$ Cl + H$_2$O reaction},
  journal = {Chin. J. Chem. Phys.},
  volume = {37},
  number = {2},
  pages = {211--220},
  year = {2024},
  doi = {10.1063/1674-0068/cjcp2401003}
}

@article{Wang2023HHD,
  author = {Wang, Yufeng and Huang, Jiayu and Wang, Wei and Du, Tianyu and Xie, Yurun and Ma, Yuxin and Xiao, Chunlei and Zhang, Zhaojun and Zhang, Dong H. and Yang, Xueming},
  title = {Stereodynamical control of the H + HD $\rightarrow$ H$_2$ + D reaction through HD reagent alignment},
  journal = {Science},
  volume = {379},
  number = {6628},
  pages = {191--195},
  year = {2023},
  doi = {10.1126/science.ade7471}
}

@article{Zhao2021OHQuench,
  author = {Zhao, Bin and Han, Shanyu and Malbon, Christopher L. and Manthe, Uwe and Yarkony, David R. and Guo, Hua},
  title = {Full-dimensional quantum stereodynamics of the non-adiabatic quenching of OH(A$^2\Sigma^+$) by H$_2$},
  journal = {Nat. Chem.},
  volume = {13},
  number = {9},
  pages = {909--915},
  year = {2021},
  doi = {10.1038/s41557-021-00730-1}
}

@article{Jambrina2023D2,
  author = {Jambrina, Pablo G. and Croft, James F. E. and Zuo, Junxiang and Guo, Hua and Balakrishnan, Naduvalath and Aoiz, F. Javier},
  title = {Stereodynamical control of cold collisions between two aligned D$_2$ molecules},
  journal = {Phys. Rev. Lett.},
  volume = {130},
  number = {3},
  pages = {033002},
  year = {2023},
  doi = {10.1103/PhysRevLett.130.033002}
}

@article{Xu2025ClH2,
  author = {Xu, Xiaoxi and Buren, Bayaer and Chen, Maodu},
  title = {Stereodynamical control of resonances in the Cl + H$_2(v=1,j=1)\rightarrow$ HCl + H reaction},
  journal = {Phys. Chem. Chem. Phys.},
  volume = {27},
  number = {14},
  pages = {7250--7257},
  year = {2025},
  doi = {10.1039/D4CP04733H}
}

@article{Xu2025HBr,
  author = {Xu, Xiaoxi and Wang, Zequn and Chen, Maodu},
  title = {Comparing abstraction and exchange channels in the H + HBr reaction: A stereodynamical control perspective},
  journal = {J. Chem. Phys.},
  volume = {163},
  number = {10},
  pages = {104302},
  year = {2025},
  doi = {10.1063/5.0292694}
}

@article{Balakrishnan2024,
  author = {Balakrishnan, Naduvalath and Jambrina, Pablo G. and Croft, James F. E. and Guo, Hua and Aoiz, F. Javier},
  title = {Quantum stereodynamics of cold molecular collisions},
  journal = {Chem. Commun.},
  volume = {60},
  pages = {1239--1256},
  year = {2024},
  doi = {10.1039/D3CC04762H}
}

@article{deMiranda2004,
  author = {de Miranda, Marcelo P. and Aoiz, F. Javier and S{\'a}ez-R{\'a}banos, Vicente and Brouard, Mark},
  title = {Spatial distributions of angular momenta in quantum and quasiclassical stereodynamics},
  journal = {J. Chem. Phys.},
  volume = {121},
  pages = {9830--9843},
  year = {2004},
  doi = {10.1063/1.1809117}
}

@article{deMiranda1998,
  author = {de Miranda, Marcelo P. and Clary, David C. and Castillo, Jesus F. and Manolopoulos, David E.},
  title = {Using quantum rotational polarization moments to describe the stereodynamics of the {H} + {D}$_2(v=0,j=0)\rightarrow$ {HD}$(v',j')$ + {D} reaction},
  journal = {J. Chem. Phys.},
  volume = {108},
  number = {8},
  pages = {3142--3153},
  year = {1998},
  doi = {10.1063/1.476369}
}

@article{GonzalezSanchez2011,
  author = {Gonz{\'a}lez-S{\'a}nchez, L. and Vasyutinskii, O. and Zanchet, A. and Sanz-Sanz, C. and Roncero, O.},
  title = {Quantum stereodynamics of {Li} + {HF} reactive collisions: The role of reactant polarization on the differential cross section},
  journal = {Phys. Chem. Chem. Phys.},
  volume = {13},
  pages = {13656--13669},
  year = {2011},
  doi = {10.1039/C0CP02452J}
}

@article{jambrina_angular_2018,
  author = {Jambrina, P. G. and Men{\'e}ndez, M. and Aoiz, F. J.},
  title = {Angular momentum--scattering angle quantum correlation: A generalized deflection function},
  journal = {Chem. Sci.},
  volume = {9},
  number = {21},
  pages = {4837--4850},
  year = {2018},
  doi = {10.1039/C7SC05489K}
}

@article{aoiz_new_2015,
	title = {A new perspective: imaging the stereochemistry of molecular collisions},
	volume = {17},
	doi = {10.1039/C5CP03273C},
	pages = {30210--30228},
	number = {45},
	journal = {Phys. Chem. Chem. Phys.},
	author = {Aoiz, F. J. and Brouard, M. and Gordon, S. D. S. and Nichols, B. and Stolte, S. and Walpole, V.},
	year = {2015},
}

@article{de_miranda_interpretation_2004,
	title = {Interpretation of Quantum and Classical Angular Momentum Polarization Moments},
	volume = {93},
	doi = {10.1103/PhysRevLett.93.083201},
	pages = {083201},
	number = {8},
	journal = {Phys. Rev. Lett.},
	author = {de Miranda, Marcelo P. and Aoiz, F. Javier},
	year = {2004},
}

@article{jambrina_stereodynamic_2021,
	title = {Stereodynamic control of cold rotationally inelastic {CO} + {HD} collisions},
	volume = {23},
	doi = {10.1039/D1CP02755G},
	pages = {19364--19374},
	number = {35},
	journal = {Phys. Chem. Chem. Phys.},
	author = {Jambrina, Pablo G. and Croft, James F. E. and Balakrishnan, Naduvalath and Aoiz, F. Javier},
	year = {2021},
}

@article{liu_dynamics_2012,
	title = {The dynamics of the {D}$_2$ + {OH} → {HOD} + {D} reaction: A combined theoretical and experimental study},
	volume = {157},
	doi = {10.1039/C2FD20018J},
	pages = {101--111},
	number = {0},
	journal = {Faraday Discuss.},
	author = {Liu, Shu and Xiao, Chunlei and Wang, Tao and Chen, Jun and Yang, Tiangang and Xu, Xin and Zhang, Dong H. and Yang, Xueming},
	year = {2012},
}

@article{tan_revealing_2025,
	title = {Revealing umbrella bending as a reporter mode in the {D} + {CH}$_4$ reaction},
	volume = {16},
	doi = {10.1038/s41467-025-61117-1},
	pages = {5893},
	number = {1},
	journal = {Nat. Commun.},
	publisher = {Nature Publishing Group},
	author = {Tan, Yuxin and Zhao, Bin and Yuan, Daofu and Li, Fan and Yu, Shanshan and Jin, Mengda and Zhang, Yu and Luo, Chang and Chen, Wentao and Wang, Tao and Zhu, Jikai and Wang, Ziwei and Yang, Tiangang and Liu, Shu and Manthe, Uwe and Wang, Xingan and Zhang, Dong H. and Yang, Xueming},
	year = {2025},
}

@article{loesch_steric_1993,
	title = {Steric effects in the state specific reaction {Li} + {HF}$(v=1,j=1,m=0)\rightarrow$ {LiF} + {H}},
	volume = {98},
	doi = {10.1063/1.464388},
	pages = {9570--9584},
	number = {12},
	journal = {J. Chem. Phys.},
	author = {Loesch, H. J. and Stienkemeier, F.},
	year = {1993},
}

@article{loesch_effect_1994,
	title = {Effect of reagent alignment on the product state distribution in the reaction {Sr} + {HF}$(v=1,j=1)\rightarrow$ {SrF}$(v',j')$ + {H}},
	volume = {100},
	doi = {10.1063/1.466942},
	number = {1},
    pages = {740--743},
	journal = {J. Chem. Phys.},
	author = {Loesch, H. J. and Stienkemeier, F.},
	year = {1994},
}

@article{loesch_steric_1994,
	title = {Steric effects in total integral reaction cross sections for {Sr} + {HF}$(v=1, j=1,m=0)\rightarrow$ {SrF} + {H}},
	volume = {100},
	doi = {10.1063/1.466312},
	pages = {4308--4315},
	number = {6},
	journal = {J. Chem. Phys.},
	author = {Loesch, H. J. and Stienkemeier, F.},
	year = {1994},
}

@article{loesch_huge_1991,
	title = {Huge steric effect in the reaction {Li} + {HF}$(v=1,j=1)\rightarrow$ {LiF} + {H}},
	volume = {95},
	doi = {10.1063/1.460785},
	pages = {3841--3842},
	number = {5},
	journal = {J. Chem. Phys.},
	author = {Loesch, H. J. and Stenzel, E. and Wüstenbecker, B.},
	year = {1991},
}

@article{aldegunde_stereodynamics_2011,
	title = {Stereodynamics of the {F} + {HD}$(v = 0, j = 1)$ reaction: direct vs. resonant mechanisms},
	volume = {13},
	doi = {10.1039/c0cp02457k},
	pages = {8345--8358},
	number = {18},
	journal = {Phys. Chem. Chem. Phys.},
	author = {Aldegunde, Jesús and Jambrina, Pablo G. and de Miranda, Marcelo P. and Rábanos, Vicente Sáez and Aoiz, F. Javier},
	year = {2011},
}

@article{pan_direct_2017,
	title = {Direct mapping of the angle-dependent barrier to reaction for Cl + {CHD}$_3$ using polarized scattering data},
	volume = {9},
	doi = {10.1038/nchem.2858},
	pages = {1175--1180},
	number = {12},
	journal = {Nat. Chem.},
	author = {Pan, Huilin and Wang, Fengyan and Czakó, Gábor and Liu, Kopin},
	year = {2017},
}

@article{sharples_non-intuitive_2018,
	title = {Non-intuitive rotational reorientation in collisions of {NO}(A$^2\Sigma^+$) with Ne from direct measurement of a four-vector correlation},
	volume = {10},
	doi = {10.1038/s41557-018-0121-9},
	pages = {1148--1153},
	number = {11},
	journal = {Nat. Chem.},
	author = {Sharples, Thomas R. and Leng, Joseph G. and Luxford, Thomas F. M. and {McKendrick}, Kenneth G. and Jambrina, Pablo G. and Aoiz, F. Javier and Chandler, David W. and Costen, Matthew L.},
	year = {2018},
}

@article{paterson_orientation_2008,
	title = {Orientation and alignment depolarization in {OH}($X^2\Pi$) + Ar/He collisions},
	volume = {129},
	doi = {10.1063/1.2967861},
	pages = {074304},
	number = {7},
	journal = {J. Chem. Phys.},
	author = {Paterson, Grant and Marinakis, Sarantos and Costen, Matthew L. and {McKendrick}, Kenneth G. and Kłos, Jacek and Toboła, Robert},
	year = {2008},
}

@article{brouard_rotational_2013,
	title = {Rotational alignment effects in {NO}($X$) + Ar inelastic collisions: An experimental study},
	volume = {138},
	doi = {10.1063/1.4792159},
	pages = {104310},
	number = {10},
	journal = {J. Chem. Phys.},
	author = {Brouard, M. and Chadwick, H. and Eyles, C. J. and Hornung, B. and Nichols, B. and Aoiz, F. J. and Jambrina, P. G. and Stolte, S.},
	year = {2013},
}

@article{nichols_steric_2015,
	title = {Steric effects and quantum interference in the inelastic scattering of {NO}($X$) + Ar},
	volume = {6},
	doi = {10.1039/C4SC03842H},
	pages = {2202--2210},
	number = {4},
	journal = {Chem. Sci.},
	author = {Nichols, B. and Chadwick, H. and Gordon, S. D. S. and Eyles, C. J. and Hornung, B. and Brouard, M. and Alexander, M. H. and Aoiz, F. J. and Gijsbertsen, A. and Stolte, S.},
	year = {2015},
}

@article{wang_differential_2016,
	title = {Differential steric effects in Cl reactions with aligned {CHD}$_3$(\textit{v}$_1$ = 1) by the R(0) and Q(1) transitions. {II}. Abstracting the unexcited D-atoms},
	volume = {145},
	doi = {10.1063/1.4964653},
	pages = {144306},
	number = {14},
	journal = {J. Chem. Phys.},
	author = {Wang, Fengyan and Liu, Kopin},
	year = {2016},
}

@article{heid_side-impact_2019,
  author = {Heid, Cornelia G. and Walpole, Victoria and Brouard, Mark and Jambrina, Pablo G. and Aoiz, F. Javier},
  title = {Side-impact collisions of {Ar} with {NO}},
  journal = {Nat. Chem.},
  volume = {11},
  pages = {662--668},
  year = {2019},
  doi = {10.1038/s41557-019-0272-3}
}

@article{wang_steric_2011,
	title = {Steric Control of the Reaction of {CH} Stretch–Excited {CHD}$_{\textrm{3}}$ with Chlorine Atom},
	volume = {331},
	doi = {10.1126/science.1199771},
	pages = {900--903},
	number = {6019},
	journal = {Science},
	author = {Wang, Fengyan and Lin, Jui-San and Liu, Kopin},
	year = {2011},
}

@article{liu_vibrational_2016,
	title = {Vibrational Control of Bimolecular Reactions with Methane by Mode, Bond, and Stereo Selectivity},
	volume = {67},
	doi = {10.1146/annurev-physchem-040215-112522},
	pages = {91--111},
	number = {1},
	journal = {Annu. Rev. Phys. Chem.},
	author = {Liu, Kopin},
	year = {2016},
}

\end{document}